\documentclass{aa}
\let\linenumbers\relax

\usepackage{graphicx}
\usepackage{amsmath}
\usepackage{amssymb}
\usepackage{bm}
\usepackage{url}
\usepackage[colorlinks=true,citecolor=blue,linkcolor=blue,urlcolor=blue]{hyperref}

\providecommand{\apjl}{ApJ}
\providecommand{\apjs}{ApJS}

\providecommand{\aap}{A\&A}

\newcommand{\PB}{P_{\rm B}}
\newcommand{\Ps}{P_{\rm s}}
\newcommand{\as}{a_{\rm s}}
\newcommand{\Ms}{M_{\rm s}}
\newcommand{\Mp}{M_{\rm p}}
\newcommand{\Pmax}{P_{\rm max}}
\newcommand{\Z}{\mathcal{Z}}
\newcommand{\Lik}{\mathcal{L}}
\newcommand{\dd}{\mathrm{d}}
\newcommand{\frc}{\operatorname{frac}}

\begin{document}

\title{Exomoon searches in stellar light curves within seconds\\ using vernier coordinates}

\titlerunning{Exomoon searches with vernier coordinates}
\authorrunning{M. Hippke \& R. Heller}

\author{Michael Hippke\inst{1}
        \and
        Ren{\'e} Heller\inst{2}}

\institute{Sonneberg Observatory, Sternwartestr. 32, 96515 Sonneberg, Germany\\
           \email{michael@hippke.org}
           \and
           Max-Planck-Institut f{\"u}r Sonnensystemforschung, Justus-von-Liebig-Weg 3, 37077 G{\"o}ttingen, Germany\\
           \email{heller@mps.mpg.de}}

\date{Received ; accepted }

\abstract
{The planets of the Solar System host hundreds of moons, but no moon around an extrasolar planet (exomoon) has been confirmed. In space-based stellar photometry, photodynamical transit searches compare the Bayesian evidence of planet--moon and planet-only models, but current software needs hours per planet, too slow for missions such as Kepler and soon PLATO. Moreover, because transits sample the moon's orbit only once per planetary revolution, its period posterior fractures into hundreds of narrow aliases, which nested sampling in period--phase space explores with $\sim 10^9$ likelihood evaluations and often still without reproducible evidences.}
{Our goal is to make photodynamical exomoon searches reproducible and fast enough to screen a thousand Kepler planets within a few hours on one CPU core, instead of CPU-months or years as previously with \textsc{Pandora}~1.3. We seek a parametrisation of the moon's orbit in which period aliases no longer trap the sampler and the evidence stays unchanged.}
{We introduce vernier coordinates, which replace the moon's period and phase offset with its phase at a reference transit, its fractional phase advance per planetary orbit, and the integer number of moon orbits per planetary orbit. They line up the aliases as neighbouring likelihood plateaus, and a closed-form importance weight keeps the inference exact. We combine them with a faster photodynamical model and a compiled nested sampler.}
{With \textsc{Pandora}~2.0, an exomoon search needs only $10^6$ likelihood evaluations to reach $99.9\,\%$ recall at a false-alarm rate below $0.3\,\%$. This takes a few CPU-seconds per light curve, more than $10^4$ times faster than full \textsc{Pandora}~1.3 fits. Full characterisation of a flagged candidate still requires $\sim 10^9$ evaluations, but converges to reproducible posteriors and evidences.}
{The transformation applies wherever periodic signals are sampled stroboscopically and could similarly accelerate other software in astronomy and beyond. The framework is implemented in the open-source package \textsc{Pandora} (\texttt{https://github.com/hippke/pandora}).}

\keywords{planets and satellites: detection -- techniques: photometric -- methods: statistical -- methods: numerical}

\maketitle
\nolinenumbers

\section{Introduction}\label{sec:intro}

Photodynamical exomoon searches model the joint transit light curve of a
planet and its satellite (or moon), capturing the satellite's transit across
the stellar disk, the planet's reflex motion around the planet--satellite
barycentre, and mutual planet--satellite eclipses
\citep{Kipping2009, Kipping2011, HippkeHeller2022}. To determine whether a
light curve harbours a satellite, these searches compare the Bayesian evidence
of a planet--moon model against that of a planet-only model
\citep{Kipping2012, TeacheyKipping2018, Kipping2022}, most commonly via nested
sampling \citep{Skilling2006, Buchner2023}. Computing a reliable evidence,
however, has proved difficult, because the posterior of the satellite's
orbital period forms a comb of hundreds of narrow alias modes, whose relative
weights a sampler must recover before it can return valid evidences and
orbital constraints.

This comb of aliases arises directly from the stroboscopic cadence of transit
observations. The planet--satellite system is observed only during brief planetary transits separated by a full planetary period. The data therefore tightly constrain the satellite's fractional phase advance between transits, but
barely constrain the integer number of complete revolutions elapsed in the
interim. In conventional period--phase coordinates, each candidate integer
orbit count forms an isolated, heavily sheared mode in parameter space. Here
we show that a change of variables aligns these isolated modes into adjacent
likelihood plateaus, that is, neighbouring ranges of the satellite's orbital
period and phase over which the planet--moon model fits the light curve almost
equally well. This makes the sampling reproducible from run to run and
reduces the cost of a reproducible evidence by about two orders of magnitude,
while the physical model, the prior, and the Bayesian evidence remain
unchanged.

We refer to the satellite phase at a central reference transit, the
fractional phase advance per planetary orbit, and the integer number of
satellite orbits per planetary orbit as vernier coordinates. The name
recalls the vernier scale \citep{Vernier1631}, which measures a fractional
subdivision of a main scale by identifying where two graduations of slightly
different spacing align \citep{Kwan2011}. In an exomoon light curve, the
planetary and satellite orbital cycles provide the two scales, and successive
transits measure their accumulated fractional mismatch.

The wall-clock time of a light-curve fit, which decides whether exomoon
searches can scale to large surveys, is set by three factors, namely the
number of required likelihood evaluations, the execution time of the
photodynamical forward model, and the per-evaluation bookkeeping overhead of
the nested sampler. In conventional coordinates, even a single run
that fails to equilibrate the alias weights requires $\sim 10^9$ likelihood
evaluations (Sect.~\ref{sec:native}). The previous release,
\textsc{Pandora}~1.3, runs at roughly $1.4\times 10^4$ evaluations per second
when combined with a standard Python nested sampler \citep{HippkeHeller2022}.
At this rate, the $10^9$ evaluations of a single fit take about one CPU-day
per light curve, which puts a comprehensive search of the thousands of
candidate systems observed by Kepler and TESS, and of the many more that PLATO
will add, out of reach.

In this work, we reduce all three factors. Our main conceptual advance
concerns the first, the number of likelihood evaluations that a fit requires.
Besides making full posterior exploration reproducible, vernier coordinates
decouple exomoon detection from full orbital characterisation.
A few short nested-sampling runs suffice to determine whether a light curve contains a moon, because all period aliases collapse onto a single shared band in the two phase coordinates.

Sections~\ref{sec:transform}--\ref{sec:symmetries} introduce vernier
coordinates, the exact importance weight that preserves prior and evidence,
and the remaining symmetries. Sections~\ref{sec:speed} and \ref{sec:sampler}
summarise the accelerated forward model and the compiled nested sampler
\textsc{Epimetheus}, with technical details in the appendices.
Section~\ref{sec:results} demonstrates the gain numerically,
Sect.~\ref{sec:search} calibrates a detection protocol on injection--retrieval
trials and Kepler photometry, and Sects.~\ref{sec:discussion} and
\ref{sec:conclusions} discuss and conclude.

\section{Vernier coordinates}\label{sec:comb}\label{sec:transform}

\subsection{Forward model and the aliasing bottleneck}\label{sec:model}

We adopt the circular-orbit, 15-parameter photodynamical model of
\textsc{Pandora} \citep{HippkeHeller2022}, specified by the parameter vector
\begin{equation}
  \begin{aligned}
  \bm\theta=\big(&R_\star,\PB,a_{\rm B},r_{\rm p},b,T_0,\Mp,\\
                &r_{\rm s},\Ps,\tau,\Omega_{\rm s},i_{\rm s},\Ms,q_1,q_2\big),
  \end{aligned}
\end{equation}
where the subscripts $\star$, $\rm p$, and $\rm s$ denote the star, the planet, and the satellite, and $\rm B$ denotes the planet--satellite barycentre. Our notation for the period--phase space follows \citet{Heller2016}. The first seven parameters describe the star and the barycentric orbit,
namely the stellar radius $R_\star$, the
orbital period $\PB$ and semimajor axis $a_{\rm B}$ of the barycentre, the planetary
radius $r_{\rm p}$ (the latter two in units of $R_\star$), the transit impact parameter
$b$, the barycentric mid-transit time $T_0$ at epoch zero, and the planetary
mass $\Mp$. The next six parameters describe the satellite and its orbit around
the planet--satellite barycentre, namely the satellite radius $r_{\rm s}$ (in units of
$R_\star$), the orbital period $\Ps$, the reference phase offset $\tau$, the
longitude of the ascending node $\Omega_{\rm s}$, the orbital inclination
$i_{\rm s}$, and the satellite mass $\Ms$. The final pair $(q_1,q_2)$
parametrises quadratic stellar limb darkening on the unit square
\citep{Kipping2013}.

Within this model, the satellite's orbital phase $\varphi(t)$ is measured in
cycles (turns) and evaluated near the barycentric mid-transit times $t_{\rm mid}(E)$ of
integer transit epochs $E$, with
\begin{align}
  \varphi(t)&=\frac{t}{\Ps}-\tau\pmod 1,\quad \tau\in[0,1), \label{eq:phase}\\
  t_{\rm mid}(E)&=T_0+E\,\PB,\quad E\in\mathbb{Z}. \label{eq:tmid}
\end{align}
When a sampler explores these native coordinates $(\Ps,\tau)$ directly, a
single fit can require $\mathcal{O}(10^9)$ likelihood evaluations, since the
posterior breaks into a comb of hundreds of narrow alias modes, each sheared
into a thin diagonal sheet with an aspect ratio of order $10^4$. Standard Markov chains rarely cross the deep low-likelihood trenches separating these sheets, so independent nested-sampling runs yield inconsistent mode weights
and discordant Bayesian evidences (Sect.~\ref{sec:native}). We now introduce
a coordinate transformation that eliminates this comb geometry, and derive its
physical structure in Sect.~\ref{sec:derivation}.

\subsection{The coordinate transformation}

The choice of coordinates follows from what a light curve actually
measures. Recorded only during transits, the data
chiefly constrain the satellite's orbital phase at the barycentric mid-transit
times $t_{\rm mid}(E)$, with a weaker constraint from its motion within each transit
(Sect.~\ref{sec:derivation}). For a circular orbit, these phases follow from
the phase at a reference transit and the constant advance between consecutive
transits. This advance is defined only modulo one, because one extra satellite
orbit per planetary orbit leaves every transit phase unchanged. The native
coordinates $(\Ps,\tau)$ mix these well-measured phases with the poorly measured
number of whole orbits, producing the comb and its shear. Samplers work best
when the data constrain each coordinate independently
\citep{Papaspiliopoulos2007}, which is why a transit ephemeris is referred to a
mid-sequence epoch to decouple it from the period \citep{Eastman2013}. We
therefore adopt the two transit phases as continuous coordinates and the
whole-orbit count as a separate integer, like a vernier scale reading the
fraction on a fine scale and the integer part on a main scale
\citep{Vernier1631}.

To align the isolated alias modes into a single band of connected likelihood plateaus, we refer the satellite's phase to the middle of the observed transit
sequence and split the period ratio $f=\PB/\Ps$ into its
fractional and integer parts. Let $E_c$ be the integer closest to
the mean observed transit epoch. Its mid-transit time is
\begin{equation}
  t_{\rm mid}(E_c)=T_0+E_c\,\PB. \label{eq:tmid_ref}
\end{equation}
We then replace the native pair $(\Ps,\tau)$ with the three vernier
coordinates
\begin{equation}
  \begin{aligned}
  \varphi_c&=\frac{t_{\rm mid}(E_c)}{\Ps}-\tau\pmod 1,\\
  r&=\frc\!\left(\frac{\PB}{\Ps}\right),\\
  n&=\left\lfloor\frac{\PB}{\Ps}\right\rfloor.
  \end{aligned}
  \label{eq:forward}
\end{equation}
Here $\varphi_c\in[0,1)$ is the satellite phase at the central reference
transit, $r\in[0,1)$ is the fractional phase advance per planetary orbit,
and $n\in\mathbb{Z}_{\ge 0}$ is the integer number of completed satellite
orbits per planetary orbit, subject to $n+r>0$. This condition excludes only
$n=r=0$, for which the satellite period $\Ps=\PB/(n+r)$ would be infinite. The
value $r=0$ with $n\ge1$ remains admissible and describes an $n{:}1$ resonance
between the satellite orbit and the circumstellar orbit, in which the satellite
returns to the same phase at every transit \citep{Heller2016}. Both $\varphi_c$ and
$r$ are periodic coordinates on the unit circle. The inverse map,
which recovers the native parameters uniquely, reads
\begin{equation}
  \begin{aligned}
  \Ps&=\frac{\PB}{n+r},\\
  \tau&=\frac{t_{\rm mid}(E_c)\,(n+r)}{\PB}-\varphi_c\pmod 1.
  \end{aligned}
  \label{eq:inverse}
\end{equation}
Under this transformation, the satellite phase at any barycentric transit epoch
$E$ simplifies to
\begin{equation}
  \varphi_E=\varphi_c+(E-E_c)r\pmod 1. \label{eq:phase_new}
\end{equation}
The integer orbit count $n$ does not appear in Eq.~(\ref{eq:phase_new}), so stepping $n$ at fixed $(\varphi_c,r)$
leaves the satellite phase at every transit centre unchanged. A sampler can
therefore move directly between adjacent period aliases without crossing deep
likelihood valleys.

Although the sampler operates in a 16-dimensional coordinate space, replacing
$(\Ps,\tau)$ with $(\varphi_c,r,n)$ while keeping the remaining 13
parameters unchanged, the physical model retains its original 15 degrees of
freedom. The pair $(n,r)$ merely partitions the continuous period ratio
$f$ into an integer index and a fractional remainder, making the map
bijective across the physical domain. At each likelihood evaluation,
Eq.~(\ref{eq:inverse}) converts $(\varphi_c,r,n)$ back into
$(\Ps,\tau)$ before calling the unmodified forward model, and an analytic
importance weight carries the native prior over to the new coordinates
(Sect.~\ref{sec:prior}).

\subsection{Physical origin and remaining period constraints}
\label{sec:derivation}\label{sec:alias}

Three physical properties of transit photometry govern how the likelihood
depends on $(\varphi_c,r,n)$.

\subsubsection{Stroboscopic sampling and the fractional advance}\label{sec:single}
Planetary transits sample the satellite orbit stroboscopically once per
planetary revolution, producing the classical timing and transit-chord
degeneracies of exomoon photometry
\citep{Kipping2009, Kipping2011, Heller2014, HellerHippke2022}. Substituting the mid-transit times $t_{\rm mid}(E)$ from Eq.~(\ref{eq:tmid}) into
Eq.~(\ref{eq:phase}) gives the transit phases
$\varphi_E=\varphi_0+E\,\PB/\Ps\pmod 1$. If we decompose the number of
satellite revolutions per planetary orbit into its integer and fractional parts,
\begin{equation}
  f=\frac{\PB}{\Ps}=n+r, \label{eq:f}
\end{equation}
the integer product $E\,n$ vanishes modulo one at every integer epoch $E$,
leaving $\varphi_E=\varphi_0+E\,r\pmod 1$. The observed positions of the
satellite at mid-transit therefore constrain the fractional advance $r$,
while leaving the whole-orbit count $n$ unconstrained.  \citet{Heller2016} introduced this decomposition as
$\PB=(n+r)\,\Ps$ and showed that planetary transit timing and duration
variations determine the remainder $r$ but not the integer $n$. In
their TTV--TDV diagram, $r$ appears as the constant angle $\rho=2\pi r$ between
consecutive transits. For a nearly edge-on orbit, the mirrored phases
$\varphi_E$ and $-\varphi_E$ yield identical mid-transit separations, a
discrete symmetry that we address in Sect.~\ref{sec:symmetries}.

\subsubsection{Reference epoch and phase--period shear}
In native coordinates, holding the physical transit phase $\varphi_c$ fixed
requires the epoch-zero phase offset $\tau=t_{\rm mid}(E_c)/\Ps-\varphi_c\pmod 1$ to vary
with period at the rate $\partial\tau/\partial\Ps=-t_{\rm mid}(E_c)/\Ps^2$. When $t_{\rm mid}(E_c)\gg\Ps$,
this derivative shears every period alias into a steeply tilted diagonal ribbon
in the $(\Ps,\tau)$ plane. Parametrising the orbit directly by $\varphi_c$ at
the reference mid-transit time $t_{\rm mid}(E_c)$ eliminates this time-origin shear and leads directly
to Eq.~(\ref{eq:phase_new}). Choosing $E_c$ near the midpoint of the time
series further minimises the residual covariance between $\varphi_c$ and
$r$ \citep{Eastman2013}.

\subsubsection{Intra-transit motion and Keplerian scaling}\label{sec:envelope}
\begin{figure*}[t]
\centering
\includegraphics[width=\textwidth]{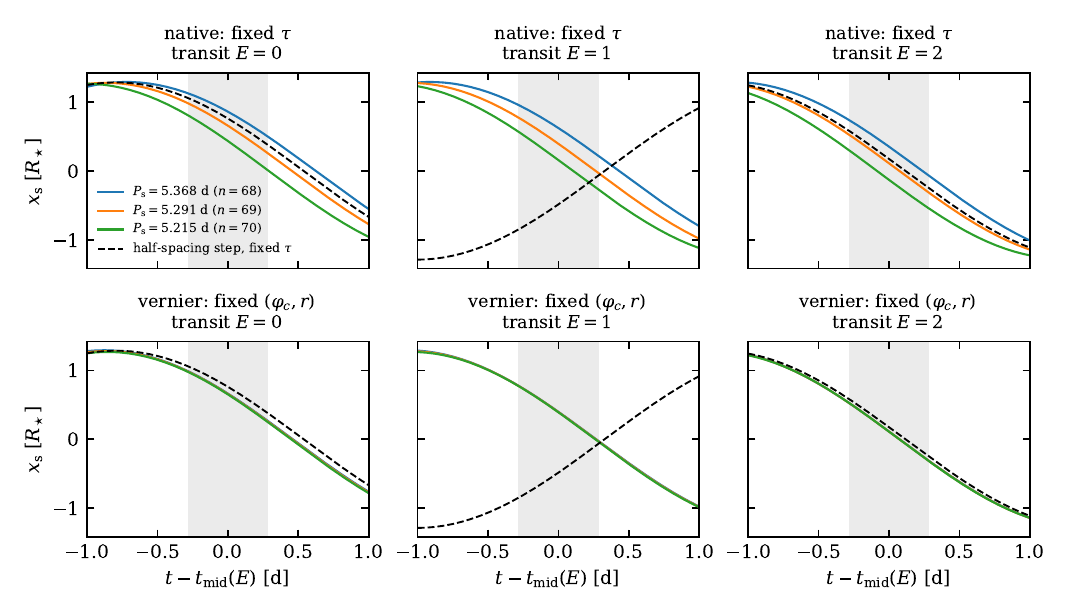}
\caption{Sky-projected planet--satellite separation in stellar-radius units
near three consecutive barycentric transits (grey shaded bands mark the
planetary transit). Both rows evaluate the same three satellite periods,
$\Ps=\PB/(n+0.036)$ for $n=68$, 69, and 70, with $\as$ set by Kepler's third
law, for $\Omega_{\rm s}=0^\circ$ and $i_{\rm s}=90^\circ$, so that $x_{\rm s}=\as\cos(2\pi\varphi)$. The central ($n=69$) orbit is identical in both panels. Top: stepping
between alias periods in native coordinates at fixed $\tau$ shifts the
satellite phase at all three transits. Bottom: stepping between the same periods
in vernier coordinates at fixed $(\varphi_c,r)=(0.20,0.036)$ preserves the
transit phases across all epochs despite period steps of $\approx 0.08$\,d.
The dashed curve in both panels shows the effect of increasing $\Ps$ by half an
alias spacing at fixed $\tau$, which places the satellite far out of phase already at the reference
transit ($E=1$).\label{fig:stroboscope}}
\end{figure*}

While mid-transit positions depend only on $(\varphi_c,r)$, two secondary
effects within each transit window $|\Delta t|\lesssim T_{\rm w}/2$, where
$\Delta t=t-t_{\rm mid}(E)$ and $T_{\rm w}$ is the time span during which the planet
or the satellite transits the star, restore a
weak dependence on $n$. First, the satellite's phase advances continuously
during the transit according to
\begin{equation}
  \varphi\big(t_{\rm mid}(E)+\Delta t\big)=\varphi_E+
  f\,\frac{\Delta t}{\PB}\pmod 1. \label{eq:intra}
\end{equation}
According to Eq.~(\ref{eq:intra}), a change $\delta f$ in the period
ratio shifts the satellite phase at the edges of the transit window,
$|\Delta t|\simeq T_{\rm w}/2$, by $\delta\varphi=\delta f\,T_{\rm w}/(2\PB)$. The light
curve registers this shift only if $\delta\varphi$ exceeds the phase precision
$\sigma_\varphi$ of the measurement. Setting $\delta\varphi=\sigma_\varphi$ yields the
smallest resolvable change in $f$, so the intra-transit motion constrains the
period ratio only to within
\begin{equation}
  \sigma_f\simeq\sigma_\varphi\frac{2\PB}{T_{\rm w}}. \label{eq:sigmaf}
\end{equation}
For a typical long-period system with $\PB=365$\,d, transit window
$T_{\rm w}\approx1$\,d, and phase precision $\sigma_\varphi\approx3\times10^{-3}$,
Eq.~(\ref{eq:sigmaf}) gives $\sigma_f\approx2$, spanning several adjacent
integers $n$. Second, Kepler's third law links the satellite period to the
physical scale of its orbit through
\begin{equation}
  \as=\left[G(\Mp+\Ms)\left(\frac{\Ps}{2\pi}\right)^2\right]^{1/3}.
  \label{eq:kepler}
\end{equation}
At fixed masses and planetary period, the scaled semimajor axis obeys
$\as\propto f^{-2/3}$, so a unit step in $n$ changes $\as$ by only a fraction
$\approx 2/(3f)$, which is partially degenerate with $\Mp$, $\Ms$, and
$R_\star$. Together, intra-transit motion and Keplerian scaling impose a broad,
smooth envelope over $n$. Incrementing $n$ at fixed vernier phases
$(\varphi_c,r)$ therefore produces nearly identical transit light curves,
whereas incrementing $\Ps$ at fixed native $\tau$ does not
(Fig.~\ref{fig:stroboscope}). The isolated period aliases of the native
parametrisation thereby become an unbroken chain of overlapping likelihood plateaus.

\subsection{Consequences for sampling}\label{sec:consequences}

How a sampler copes with this uneven knowledge, tight in $(\varphi_c,r)$ and
weak in $n$, depends on how it is laid out in parameter space, which we now
compare for the native and the vernier parametrisation.

In native coordinates, the same well-measured fractional phase advance $\hat r$
splits the period posterior into discrete modes at
$\Ps^{(n)}=\PB/(n+\hat r)$ whose mode spacing and individual mode width are
\begin{align}
  \Delta\Ps&\simeq\frac{\Ps^2}{\PB}, \label{eq:spacing}\\
  \sigma_{\Ps}&=\frac{\Ps^2}{\PB}\sigma_r. \label{eq:width}
\end{align}
Their ratio, the duty cycle $\sigma_{\Ps}/\Delta\Ps\simeq\sigma_r$, is the
tiny fraction of the $\Ps$ axis that carries any likelihood at all, so each
alias is a narrow tooth of the comb, separated from its neighbours by wide
expanses of negligible likelihood. This geometry is unfavourable for both local and global
proposal mechanisms in nested sampling. Local random-walk or slice chains
rarely cross the likelihood gaps of width $\Delta\Ps$, and ensemble samplers
that propose steps along difference vectors between live points in distinct
modes seldom align with the thin, sheared sheets inside each mode. In our
benchmark retrieval problem (Sect.~\ref{sec:results}), the principal standard
deviations of a single mode in the native unit hypercube span from
$7\times10^{-6}$ to $0.3$, a ratio of $4\times10^4$ (a covariance condition number of $1.8\times10^9$).

In vernier coordinates, by contrast, all aliases occupy the same narrow interval in
$(\varphi_c,r)$ and lie side by side along the discrete axis $n$, because the
weakly constrained orbit count is now a coordinate of its own. Mapping
a continuous unit-hypercube coordinate $u_n\in[0,1)$ monotonically onto integer
$n$ places adjacent orbital aliases into consecutive hypercube intervals
(Sect.~\ref{sec:prior}). Slice-sampling chains can then step directly across
neighbouring values of $n$, equilibrating the relative weights of the aliases
and yielding reproducible Bayesian evidences (Sect.~\ref{sec:results}).

The transformation acts only on the satellite's period--phase subspace. The
smooth physical degeneracies among the remaining parameters are left unchanged.
In particular, the planet's reflex motion around the planet--satellite
barycentre couples $\PB$, $T_0$, and $\Ms$ along a single, nearly linear ridge
(with correlation coefficient $-0.99$ in our benchmark problem). Standard covariance-adapted proposals traverse such unimodal ridges without difficulty, because they are non-aliased.

\section{Exact prior and evidence}\label{sec:prior}

The vernier coordinates relabel the satellite orbit, but they must not
change what we assume about it. Our reference is the native analysis with a
prior uniform in $\Ps$, $\pi(\Ps,\tau)=\Pmax^{-1}$ on
$(0,\Pmax]\times[0,1)$ and independent of all other parameters. The same
prior has to hold in the new coordinates, otherwise the Bayesian evidence and
the marginal posteriors would differ for reasons unrelated to the sampling.
A prior density, however, is not invariant under a change of variables.
Multiplying the native prior by the Jacobian
determinant of Eq.~(\ref{eq:inverse}), $|\det J|=\Ps^2/\PB$
(Appendix~\ref{app:prior}), gives the joint density per unit $r$ and
$\varphi_c$ and per integer $n$,
\begin{equation}
  \pi(\varphi_c,r,n\,|\,\PB) = \frac{\PB}{\Pmax}\,\frac{1}{(n+r)^2}\;
  \mathbb{1}\!\left[\frac{\PB}{n+r}\leq\Pmax\right]. \label{eq:prior_new}
\end{equation}
A uniform prior in satellite period thus corresponds to a discrete prior on the
orbit count $n$ that decays as $[n(n+1)]^{-1}\sim n^{-2}$, paired with a
conditional prior on the fractional advance $r$ that is uniform to within a
factor of $(n+1)/n$ (Eqs.~(\ref{eq:prior_n}) and (\ref{eq:prior_r})).

Nested samplers explore the unit hypercube $\bm u\in[0,1)^d$ by mapping uniform
hypercube coordinates through a prior transform. Equation~(\ref{eq:prior_new})
could serve as this transform, but it couples $r$ and $n$ through the factor
$(n+r)^{-2}$. To preserve exact alignment of the alias plateaus across $n$,
the hypercube coordinate $u_r$ must map to the same physical value of $r$ for
every integer $n$. We therefore split the prior into a part that we invert
exactly and a remainder that we carry as a weight. We draw
$\varphi_c=u_{\varphi_c}$ and $r=u_r$ uniformly on $[0,1)$ and draw $n$ by
cumulative inversion from the normalised discrete marginal distribution
\begin{equation}
  q(n) = \frac{1}{Q}\left(\frac1n-\frac1{n+1}\right), \quad
  Q=\frac{1}{n_{\min}}-\frac{1}{n_{\max}+1}, \label{eq:q}
\end{equation}
over $n_{\min}\le n\le n_{\max}$. Dividing the target prior of
Eq.~(\ref{eq:prior_new}) by this proposal yields the importance weight
\begin{align}
  w(\varphi_c,r,n\,|\,\PB) &= \frac{\pi(\varphi_c,r,n\,|\,\PB)}{q(n)}
  \nonumber\\
  &= \frac{\PB\,Q}{\Pmax}\,\frac{n(n+1)}{(n+r)^2}\;
    \mathbb{1}\!\left[\frac{\PB}{n+r}\leq\Pmax\right], \label{eq:weight}
\end{align}
which, up to the normalisation factor $\PB Q/\Pmax$, is simply the conditional
prior $\pi(r\,|\,n)$ of Eq.~(\ref{eq:prior_r}). The nested sampler then explores the unit hypercube
$\bm u$ under the modified log-likelihood
\begin{equation}
  \ln\Lik'(\bm u) = \ln\Lik\big(\bm\theta(\bm u)\big) + \ln w(\bm u), \label{eq:Lprime}
\end{equation}
setting $\ln\Lik'=-\infty$ wherever $w=0$. Integrating $\Lik'(\bm u)$ over the
unit hypercube recovers the exact native Bayesian evidence, $\Z'=\Z$, and the
weighted posterior samples mapped back through Eq.~(\ref{eq:inverse})
reproduce the exact native posterior (Appendix~\ref{app:prior}). The weight is
nearly flat across each plateau, remaining within $14\,\%$ of unity for
$n\ge 7$ and within $2\,\%$ for $n\ge 50$, so it adds only a weak tilt in $r$
without disturbing the alignment of adjacent plateaus.
Appendix~\ref{app:prior} also sets the bounds $n_{\min}$ and $n_{\max}$ and
shows which prior one would adopt without the weight.

\section{Residual symmetries}\label{sec:symmetries}

Although vernier coordinates eliminate the period--phase comb, three
symmetric structures of different origin remain (Appendix~\ref{app:symmetries}).
The first is an artificial seam, as the conventional node prior
$\Omega_{\rm s}\in[0^\circ,180^\circ)$ slices any mode near
$\Omega_{\rm s}\approx 0^\circ\equiv 180^\circ$ into two halves at the phases
$\varphi_c$ and $\varphi_c+\tfrac12$. For circular satellite orbits, sampling
$\Omega_{\rm s}$ on the full periodic circle removes this seam with a double
cover that leaves the evidence unchanged. The second structure
is the physical mirror symmetry between the phases $\varphi_E$ and $-\varphi_E$
of a nearly edge-on orbit, which produces at most a few broad, well-separated
modes that nested samplers resolve without difficulty. The third is the broad
envelope over $n$ (Sect.~\ref{sec:envelope}), which still appears as a comb of
discrete teeth when mapped back to $\Ps$, but whose teeth are neighbouring
plateaus in the sampled vernier space, across which Markov chains mix freely.

\section{A fast photodynamical likelihood}\label{sec:speed}

\begin{figure}[t]
\centering
\includegraphics{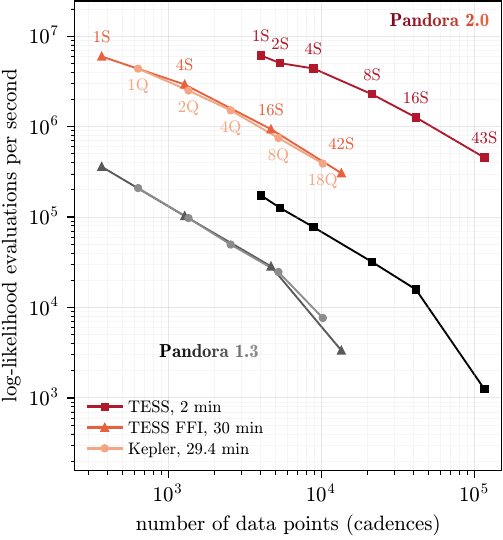}
\caption{Multicore throughput (log-likelihood evaluations per second) as a
function of the number of in-window cadences for \textsc{Pandora}~2.0 (red to
orange) and \textsc{Pandora}~1.3 (black to grey), measured across all 16 cores of a 2022 AMD
Ryzen~9 7950X. Squares denote TESS $2\,$min cadence data, triangles
denote TESS $30\,$min full-frame image data ($5\times$ supersampled), and circles
denote Kepler long-cadence data at a cadence of $29.4\,$min, with one shade per
data set. Annotations specify the number of Kepler quarters (Q) or TESS sectors
(S) included in the $3\,$d transit windows. One-time compilation and
data-loading overheads are excluded.\label{fig:speed}}
\end{figure}

\begin{figure*}[t]
\centering
\includegraphics[width=\textwidth]{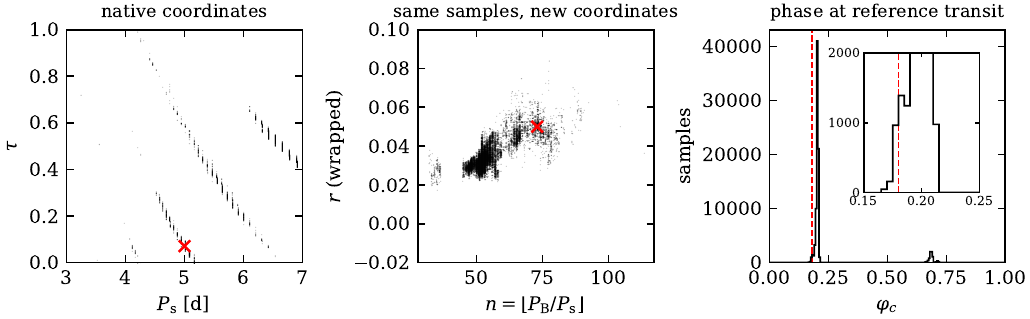}
\caption{Posterior samples from a single native-coordinate run
(\textsc{UltraNest}, seed 1) viewed in three projections. Left: zooming in to
$3<\Ps<7$\,d in the native $(\Ps,\tau)$ plane reveals isolated, steeply
sheared needles. Middle: mapping the same samples into the integer orbit count
$n$ (with small horizontal jitter added for visibility) and fractional advance
$r$ aligns all teeth into a single narrow band in $r$. Right: the
marginal distribution of the reference-transit phase $\varphi_c$ concentrates
into a sharp peak at $\varphi_c\approx0.20$, accompanied by a secondary copy at
$\varphi_c+\tfrac12\approx0.69$ created by the $\Omega_{\rm s}=0^\circ$
boundary seam of the native prior. The inset zooms into $0.15<\varphi_c<0.25$ and up to 2000 samples. Red crosses (left and middle) and the dashed red line (right) mark the injected values.\label{fig:collapse}}
\end{figure*}

Every proposal of a nested sampler evaluates the photodynamical forward model, so the execution time of a single likelihood call directly sets the
wall-clock scale of an exomoon fit. We therefore re-engineered the
\textsc{Pandora} forward model and log-likelihood evaluation to maximise
throughput while maintaining a relative flux accuracy better than $10^{-8}$
(Appendix~\ref{app:speed}). Mutual planet--satellite eclipses are now
computed analytically instead of on a pixel raster, and the limb-darkened
stellar occultation flux follows from a fast elementary series. Orbital
calculations that cannot alter the transit light curve are culled, the transit
windows are located by binary search instead of a linear scan of the full time
series, and the $\chi^2$ sum is restricted to in-transit cadences against a
pre-computed flat baseline. When benchmarked step by step on a continuous
four-year Kepler light curve without supersampling, the largest multiplicative
speed-ups come from restricting work to the active transit windows, through
binary-search windowing ($\times 6.8$), orbit culling ($\times 5.3$), and
sparse $\chi^2$ evaluation ($\times 2.1$). Vectorising the remaining in-window
orbital and flux loops accounts for the rest of the acceleration.

\label{sec:modelcalc}To quantify the net speed-up in a realistic fitting geometry, we benchmarked
the complete log-likelihood evaluation (photodynamical flux plus $\chi^2$) of
\textsc{Pandora}~2.0 against the upstream release \textsc{Pandora}~1.3
on real Kepler and TESS light curves of three planet hosts, trimmed to
$3\,$d windows around each transit as in standard analyses and spanning $400$
to $12\,000$ cadences (Fig.~\ref{fig:speed}). Throughput decreases with
cadence count for both codes, but far more gently for \textsc{Pandora}~2.0,
so the speed-up grows with data-set length, from a factor of $17$ on the
shortest data set (a single TESS sector at $30\,$min cadence) and $35$ on a
single sector of $2\,$min TESS data to $360$ on the longest series (43 TESS
sectors spanning 65 transits). There, \textsc{Pandora}~2.0 evaluates
$4.6\times10^5$ likelihoods per second, compared to $1.3\times10^3$ for \textsc{Pandora}~1.3, which
becomes memory-bound on long time series. On a single CPU core, one complete likelihood evaluation in
\textsc{Pandora}~2.0 takes just $2$--$10\,\mu$s across this range of cadence
counts.

\section{A compiled nested sampler}\label{sec:sampler}

Once a single likelihood evaluation takes only $2$--$10\,\mu$s, the nested
sampler itself becomes the computational bottleneck. The standard Python
nested samplers for which \textsc{Pandora} provides interfaces, namely
\textsc{UltraNest} \citep{Buchner2021}, \textsc{dynesty}
\citep{Speagle2020}, and \textsc{PolyChord} \citep{Handley2015}, spend
substantially more time per proposal in their own bookkeeping than in the
likelihood (Appendix~\ref{app:sampler}). In our \textsc{UltraNest} fits, the
likelihood evaluation consumes at most $19\,\%$ of the wall-clock time, so by
Amdahl's law even an infinitely fast photodynamical model could shorten the
total run time by at most a factor of $1.23$. Any further gain must therefore
come from the sampler itself, by removing the interpreter from the
per-proposal loop.

\label{sec:epimetheus}To this end, we built \textsc{Epimetheus}, a
nested slice sampler compiled end-to-end with \textsc{Numba} and distributed
with \textsc{Pandora}~2.0. Its algorithmic ingredients are standard and well
tested (Appendix~\ref{app:sampler}). Its practical advantage is that an entire nested-sampling
run executes inside a single compiled machine-code loop that invokes the
compiled \textsc{Pandora} likelihood directly, without executing a single line
of Python per proposal or per iteration. As a result, \textsc{Epimetheus} adds
only $0.24\,\mu$s of bookkeeping overhead per call to a $2.9\,\mu$s likelihood
evaluation, ensuring that $90\,\%$ of the CPU time of a complete fit is spent
evaluating the physical model. For the planet--moon model,
\textsc{Epimetheus} samples in vernier coordinates using the exact importance
weight of Eq.~(\ref{eq:weight}). For the unimodal planet-only model, it
computes the Bayesian evidence via importance sampling from a set of short
pilot runs in roughly $2\times10^6$ likelihood evaluations. For full orbital
characterisations, it verifies its own convergence automatically
(Appendix~\ref{app:sampler}).

\section{Numerical demonstration}\label{sec:results}

\subsection{Benchmark system and synthetic test suite}

To test the coordinate transformation under controlled conditions, we first
analyse the standard injection--retrieval benchmark distributed with
\textsc{Pandora} (denoted C0 in Table~\ref{tab:suite}). This
star--planet--moon system was deliberately chosen to resemble the
controversially discussed system Kepler-1625\,b
\citep{Teachey2018, Rodenbeck2018, TeacheyKipping2018, Heller2019,
Kreidberg2019, HellerHippke2024}. In our simulated system, a
Neptune-like satellite ($r_{\rm s}=0.0353\,R_\star$,
$M_{\rm s}/M_{\rm p}=0.054$, $\Ps=5$\,d, $\tau=0.07$, $\Omega_{\rm s}=0^\circ$,
$i_{\rm s}=90^\circ$, red crosses in Fig.~\ref{fig:collapse}) orbits a Jupiter-like planet ($r_{\rm p}=0.1\,R_\star$,
$M_{\rm p}=1.90\times10^{27}$\,kg, $b=0.3$) on a $\PB=365.25$\,d circular orbit
around a Sun-like star with quadratic limb-darkening coefficients
$(u_1,u_2)=(0.409,0.256)$. The synthetic photometry spans three transits, each
observed across a $2\,$d window at $30\,$min cadence ($288$ cadences in total)
with Gaussian white noise of $500\,$ppm per cadence.

We fit all 15 model parameters under independent uniform priors, whose
ranges are listed in Appendix~\ref{app:benchpriors}. Benchmark C0 serves as the baseline of a 12-system synthetic test suite
(Table~\ref{tab:suite}). Cases C1--C9 each vary a single observational or
orbital property of C0 (the number of transits, white-noise amplitude,
observing cadence, satellite presence, orbital geometry, or epoch
completeness), while K1 represents a seven-transit Kepler-like system and HH22
reproduces the four-transit system from Fig.~4 of \citet{HippkeHeller2022}.

\begin{table}[t]
\centering
\caption{Synthetic test suite. Systems C1--C9 each modify a single property of
the baseline benchmark C0.\label{tab:suite}}
\begin{tabular}{ll}
\hline
Case & Modification relative to C0 \\
\hline
C0 & Baseline benchmark (Sect.~\ref{sec:results}) \\
C1 & 6 transits \\
C2 & 12 transits \\
C3 & Photometric noise $100\,$ppm \\
C4 & Photometric noise $2000\,$ppm \\
C5 & $2\,$min cadence, same noise per $30\,$min \\
C6 & Null control (no satellite injected) \\
C7 & $\Ps=15$\,d, $i_{\rm s}=85^\circ$, $\Omega_{\rm s}=40^\circ$ \\
C8 & 2 transits \\
C9 & 4 transit epochs, one missing \\
K1 & Kepler-like, $\PB=200$\,d, 7 transits, $300\,$ppm \\
HH22 & \citet{HippkeHeller2022}, Fig.~4, $\Ps=1.28$\,d, \\
     & $i_{\rm s}=80^\circ$, 4 transits, $10\,$min, $100\,$ppm \\
\hline
\end{tabular}
\end{table}

\subsection{The native posterior in vernier space}\label{sec:native}

\begin{figure*}[t]
\centering
\includegraphics[width=\textwidth]{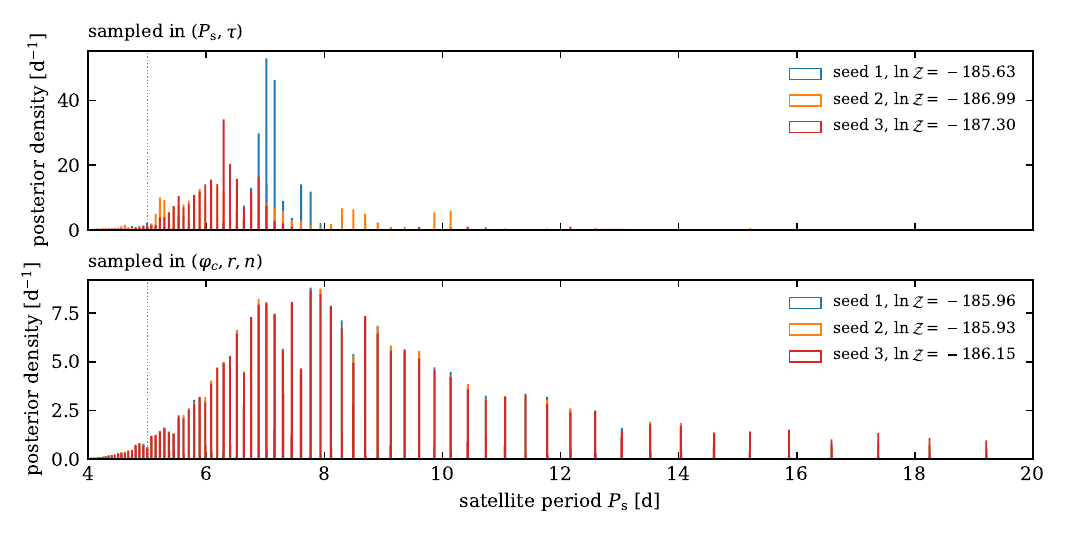}
\caption{Marginal posterior of the satellite period $\Ps$ for benchmark C0 from
three independent nested-sampling runs (coloured curves). Top: sampled in the
native coordinates $(\Ps,\tau)$ using \textsc{UltraNest} with $2000$ live
points and adaptive region slice sampling ($2.9\times10^9$ likelihood
evaluations per run). Bottom: sampled in vernier coordinates with $16\,000$
live points using an early ensemble-slice version of \textsc{Epimetheus}
($2.6\times10^8$ evaluations per run) and mapped back to $\Ps$. Both
parametrisations locate the same period teeth, but only the vernier-coordinate
runs recover reproducible tooth weights across independent seeds. The vertical
dotted line marks the injected period $\Ps=5$\,d.\label{fig:comb}}
\end{figure*}

We first sampled benchmark C0 in the native coordinates $(\Ps,\tau)$ using
\textsc{UltraNest} \citep{Buchner2021} with $2000$ live points and
region-constrained slice sampling with adaptive chain lengths. The chains failed to satisfy \textsc{UltraNest}'s internal distance criterion, and the adaptive step count therefore grew to its ceiling of $4000$ slice steps per replacement,
consuming $2.9\times10^9$ likelihood evaluations per run. Despite this large
computational budget, three independent runs with different random seeds
yielded $\ln\Z=-185.6$, $-187.0$, and $-187.3$, an inter-run standard
deviation of $0.9\,$nats, nearly an order of magnitude larger than the single-run
nominal uncertainty of $0.1\,$nats. The marginal period posteriors
reveal the reason for this discrepancy, because the satellite period fractures
into a comb of narrow teeth, and each run traps its posterior mass in a
different subset of them (Fig.~\ref{fig:comb}, top panel).

When we map the posterior samples from these native runs algebraically into
vernier coordinates without resampling (Fig.~\ref{fig:collapse}), the
comb geometry collapses into a much simpler structure. Across all three
runs, every period tooth maps onto a single tight cluster in the fractional
phase advance, $r\approx0.03$--$0.05$ (with a circular mean resultant
length $R\ge0.994$), and onto a common reference phase $\varphi_c\approx0.20$
or its node--phase double-cover image at $\varphi_c\approx0.69$
(Sect.~\ref{sec:symmetries}), within about $0.02$ turns of the injected values
$r=0.050$ and $\varphi_c=0.18$. Within an individual tooth, the marginal
widths are $\sigma_r=0.0014$--$0.0043$ and
$\sigma_{\varphi_c}=0.0015$--$0.0031$ turns, confirming the analytical
spacing-to-width relations of Eqs.~(\ref{eq:spacing})--(\ref{eq:width}).
The measured tooth spacings of $0.073$--$0.082$\,d at $\Ps=5.2$\,d and of
$0.137$\,d at $\Ps=7.1$\,d match $\Ps^2/\PB=0.074$\,d and $0.138$\,d. Across adjacent orbit counts $n$, the centre of
the $r$ cluster drifts by only $\approx0.001$ per unit step in $n$, roughly
one-third of a tooth width, confirming that neighbouring plateaus overlap
substantially in $(\varphi_c,r)$. The three native runs agree closely on
the continuous coordinates $(\varphi_c,r)$ and differ only in how they
partition weight across the integer orbit count $n$ and between the two
double-cover images, with pairwise Kolmogorov--Smirnov (KS) distances on the
$n$ marginal of $0.47$--$0.99$. Thus, the native runs successfully located the
vernier phase locus, but stalled before equilibrating the weights of the period
aliases.

\subsection{Direct test of plateau continuity}\label{sec:plateaus}

Vernier coordinates rest on the assumption that the log-likelihood varies
smoothly when stepping between adjacent integers $n$ at fixed
$(\varphi_c,r)$. We tested this assumption directly on $2000$ posterior draws
from a native run by incrementing $n\to n\pm 1$ while holding $\varphi_c$,
$r$, and all other model parameters fixed. Stepping to an adjacent plateau
changes $\ln\Lik$ by a median of just $-0.04\,$nats for $\Delta n=-1$ and
$-0.23\,$nats for $\Delta n=+1$, with $90\,\%$ of all transitions changing
$\ln\Lik$ by less than $1\,$nat. Over wider excursions, the log-likelihood
envelope falls off smoothly over 5--10 integer steps. A quadratic fit to the
median $\Delta\ln\Lik$ over $\Delta n\in[-10,+10]$ yields a curvature scale of
$\sigma_f\approx2.6$, in quantitative agreement with the analytical estimate of
Eq.~(\ref{eq:sigmaf}). By contrast, taking the smallest step in native
coordinates that reaches the adjacent period tooth, incrementing $\Ps$ by
$\Delta\Ps$ at fixed $\tau$, reduces $\ln\Lik$ by a median of $127\,$nats,
because shifting $\Ps$ at fixed $\tau$ scrambles the satellite phases at every
transit.

\subsection{Sampling efficiency and reproducibility}\label{sec:efficiency}

We next sampled benchmark C0 directly in vernier coordinates with two
independent samplers and three random seeds each. The first was an early
version of \textsc{Epimetheus} (Sect.~\ref{sec:epimetheus}) whose slice
directions were drawn from global live-point clusters without automated
convergence stopping, and the second the same \textsc{UltraNest} region-slice
sampler as in Sect.~\ref{sec:native} with a fixed chain length of 60 steps.

In vernier coordinates, the Bayesian evidence becomes precise and reproducible
at a fraction of the computational cost. With $4000$ live points and 30 slice steps
per replacement, \textsc{Epimetheus} recovers $\ln\Z=-186.10\pm0.09$
(seed-to-seed standard deviation), matching its internal statistical error
estimate in just $3.2\times10^7$ likelihood evaluations per run. Compared to
the native-coordinate reference runs, which exhibited ten times larger
seed-to-seed scatter after $2.9\times10^9$ evaluations, vernier coordinates
reduce the evaluation count by a factor of 90 while improving precision tenfold
(or by a factor of 190 in a $2000$-live-point configuration). Relative to the
planet-only evidence of $\ln\Z_{\rm planet}=-318.8$, the satellite is decisively
detected at $\Delta\ln\Z=132.8\pm0.2$.

The full marginal posterior, including the relative weights of the
80--100 period aliases, also becomes reproducible across independent seeds
(Fig.~\ref{fig:comb}, bottom panel). In every run with at least $4000$ live
points, the six most probable period teeth (at $\Ps\approx7.2$--$7.9$\,d) each
carry $3$--$4\,\%$ of the total posterior mass, and the maximum pairwise KS
distance across all 15 model parameters drops from $0.41$--$0.61$ in native
coordinates to $0.02$--$0.03$ in vernier coordinates. In all three
$16\,000$-live-point runs, the injected period ($\Ps=5$\,d, $n=73$, carrying
$0.4\,\%$ of the posterior mass) lies at a cumulative posterior probability of
$0.022$ in the lower tail of the orbital-count envelope, while the satellite
radius is accurately recovered as $r_{\rm s}=0.0351\pm0.0011\,R_\star$.

The gain is a property of the coordinate geometry rather
than of a specific sampler. When run with an identical fixed chain length of 60
slice steps, unmodified \textsc{UltraNest} converges to
$\ln\Z=-186.0\pm0.5$ in vernier coordinates, whereas in native coordinates the
exact same sampler configuration yields $\ln\Z=-188.1\pm2.5$ and fails to locate
the global maximum-likelihood mode in any seed. Only when the slice-chain
length is reduced to about the parameter dimension ($\approx 15$ steps for
our 16 coordinates) does incomplete mixing bias the vernier-coordinate evidence
(by up to $1.3\,$nats), whereas about twice the dimension ($30$ steps) suffices.

\subsection{Geometric comparison on the HH22 system}\label{sec:corner}

\begin{figure*}[t]
\centering
\includegraphics[width=\textwidth]{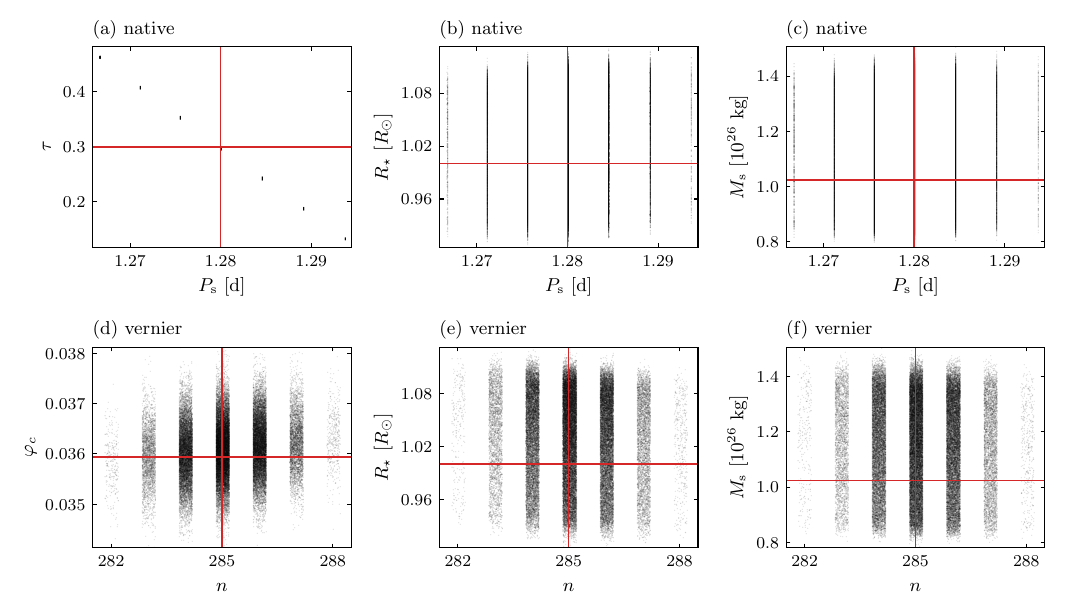}
\caption{Selected two-dimensional posterior projections of the HH22 system in
native coordinates (top row, plotted against period $\Ps$) and vernier
coordinates (bottom row, plotted against integer orbit count $n$). Columns show
the orbital phase ($\tau$ or $\varphi_c$), stellar radius $R_\star$, and
satellite mass $\Ms$. Both rows display the same posterior draws. The
node--phase double cover is folded into the canonical domain, periodic phases
are centred on their circular means, and a horizontal jitter of at most $0.18$
is applied to integer $n$ for visual clarity. Red lines indicate the injected
truth.\label{fig:corner_compare}}
\end{figure*}

Figure~\ref{fig:corner_compare} illustrates the geometric transformation on a
second benchmark, the four-transit system HH22 with a Neptune-sized
satellite on a short, inclined orbit (Table~\ref{tab:suite}).
Plotting the exact same $50\,000$ posterior draws in native coordinates (top
row) and in vernier coordinates (bottom row) isolates the purely geometric
effect of the transformation. The disconnected, sheared period--phase sheets of
the native parametrisation coalesce into a single compact band in reference
phase $\varphi_c$ across consecutive integer orbit counts $n$, while physical
correlations between orbit count, stellar radius $R_\star$, and satellite mass
$\Ms$ are preserved as smooth envelopes. Complete 15- and 16-parameter corner
plots of both representations are provided in Appendix~\ref{app:corners}
(Figs.~\ref{fig:corner_native_full} and \ref{fig:corner_vernier_full}).

\section{Exomoon detection in seconds}\label{sec:search}

An exomoon survey comprises two stages with very different computational
demands. Detection screens thousands of planetary light curves for promising
candidates and requires the log-Bayes factor
$\Delta\ln\Z=\ln\Z_{\rm moon}-\ln\Z_{\rm planet}$ only to within a few nats,
at a cost low enough to scale across entire mission catalogues.
Characterisation examines the handful of flagged candidates in detail and
requires a fully converged, self-verified posterior, including reproducible
weights across all period aliases. We first state the budget of the latter and
then show that vernier coordinates reduce the cost of detection by four orders
of magnitude.

\subsection{Cost of a full characterisation}\label{sec:fullfitcost}

Tallying all likelihood evaluations of the self-checking protocol of
\textsc{Epimetheus} (Appendix~\ref{app:fullfit}) shows that a complete
planet--moon characterisation still expends $\mathcal{O}(10^9)$ evaluations,
with a mean of $0.94\times10^9$ across the 12 synthetic systems of
Table~\ref{tab:suite} and $0.24$--$8.3\times10^9$ across 18 fits of 17 real
Kepler and TESS targets. A single run on C0 achieves a reproducible evidence
in $3.2\times10^7$ evaluations (Sect.~\ref{sec:efficiency}), so the
thirtyfold difference is the cost of the automated convergence checks. In
native coordinates, by contrast, $\mathcal{O}(10^9)$ evaluations failed to
equilibrate the period teeth of even a single run.

\begin{figure*}[t]
\centering
\includegraphics[width=\textwidth]{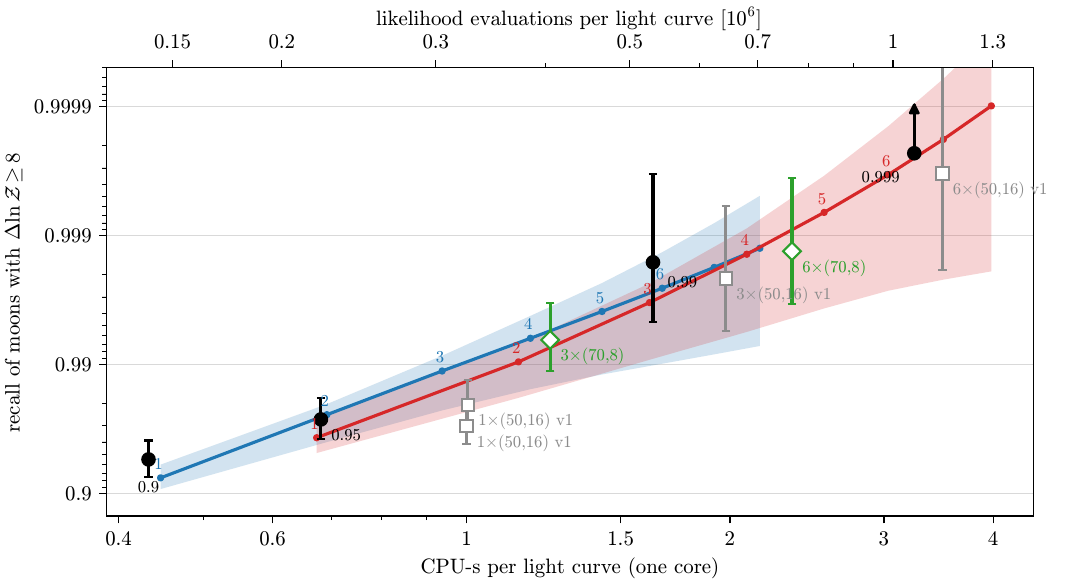}
\caption{Detection recall for well-detectable injected satellites
($\Delta\ln\Z\ge8$ in a deep reference fit) as a function of first-look search
cost, with the complementary miss rate plotted on a logarithmic vertical axis.
Each trial flags a light curve at $\Delta\ln\Z>3$ under white noise without an
epoch jackknife. Curves and shaded bands show the independent-repeat model
($k=1$--$6$ moon runs, annotated by $k$, with $5$--$95\,\%$ bootstrap intervals)
for 50 live points with 8 slice steps (blue) and 16 slice steps (red). Black
circles mark the four operational presets (labelled by nominal recall) with
$95\,\%$ binomial confidence intervals. The downward arrow at the $0.999$
preset indicates the $95\,\%$ upper limit for zero misses in $12\,992$ trials.
Grey squares denote earlier presets using a 100-live-point, 16-step planet run.
Green diamonds denote a discarded 70-live-point, 8-step configuration (both
labelled as repeats$\times$[live points, slice steps]). The bottom axis gives the
single-core CPU time, and the top axis the total likelihood evaluations per
light curve.\label{fig:recall}}
\end{figure*}

\subsection{First-look detection}\label{sec:recall}

Screening a light curve for the presence of a moon does not require
equilibrating the individual alias weights. As all period aliases share a
single locus in $(\varphi_c,r)$, even a very short nested-sampling run with few
live points rapidly locates the high-likelihood plateau band and estimates
$\ln\Z_{\rm moon}$ to within a few nats. Our rapid ``first-look'' search
therefore pairs a single 50-live-point planet-only run with $k$
independent planet--moon runs, and flags a light curve as a candidate whenever
the combined Bayes factor satisfies
$\Delta\ln\Z=\ln\Z_{\rm moon}-\ln\Z_{\rm planet}>3$.

We calibrated the recall and false-alarm rate of this first-look detector using
approximately $37\,000$ injection--retrieval trials across 680 synthetic light
curves of Jupiter-like planets observed at Kepler-like ($30\,$min) and
PLATO-like ($10\,$min) cadences, 440 of which contain an injected satellite
and 240 of which are planet-only controls. For the injected satellites, we drew the satellite radius ($1.3$--$5.5\,R_\oplus$), the orbital
semimajor axis ($0.08$--$0.45$ Hill radii), the satellite-to-planet mass ratio
($0.003$--$0.1$), and the Gaussian white noise ($100$--$4000\,$ppm per cadence)
at random across the regime that governs detectability. We call an injected moon ``well-detectable'' if a deep reference fit yields
$\Delta\ln\Z\ge8$, which holds for 232 of the 440, and define recall as the
fraction of these that the first-look search flags ($\Delta\ln\Z>3$) with
fresh random seeds on every trial. Across a grid of sampler configurations spanning 30 to 200 live
points, 8 to 32 slice steps per replacement, and $k=1$ to $6$ planet--moon
repeats, configurations of equal total evaluation count achieve nearly
identical recall. The sole exception occurs for very short chains (8 slice
steps) at recalls above $99\,\%$, where correlated misses on difficult light
curves diminish the benefit of additional repeats.

Four operational presets span the practical trade-off between recall and
computational cost (Fig.~\ref{fig:recall}). With $0.14\times10^6$ evaluations ($0.4\,$CPU-s on a single core), the
search achieves a recall of $94.5\,\%$, with $0.22\times10^6$ evaluations
($0.7\,$CPU-s) a recall of $97.3\,\%$, and with $0.53\times10^6$ evaluations
($1.6\,$CPU-s) a recall of $99.8\,\%$. With $1.0\times10^6$ evaluations
($3.3\,$CPU-s), it recovers all $12\,992$ well-detectable trials without a
single miss, which bounds the miss rate below $0.023\,\%$ at $95\,\%$
confidence. Across all four presets, the false-alarm rate on the 240 moon-free control
light curves remains below $0.3\,\%$. The constituent runs of a search are completely independent and execute in parallel across CPU cores, which reduces the wall-clock time on a modern laptop to roughly $1$--$2\,$s per light curve.
On real Kepler, K2, and TESS light curves with a simultaneous
Gaussian-process noise model, which is two to three times more computationally
expensive, a single run costs a median of $6\,$CPU-s at the $0.95$ preset and
$14\,$CPU-s at the $0.999$ preset (Appendix~\ref{app:detectcpu},
Fig.~\ref{fig:detectcpu}).
Achieving $>99\,\%$ detection recall thus requires only $\mathcal{O}(10^6)$
likelihood evaluations, three orders of magnitude fewer than a full orbital
characterisation. As shown by the model curves in Fig.~\ref{fig:recall}, the
empirical miss rate closely follows an independent-repeat scaling in which a
satellite with single-run miss probability $p_i$ is missed after $k$
independent moon runs with probability $p_i^k$. (The recall values in this
subsection refer to white noise of known amplitude under the single-pass
threshold $\Delta\ln\Z>3$, prior to applying the epoch-jackknife filter
described next.)

\begin{figure*}[t]
\centering
\includegraphics[width=\textwidth]{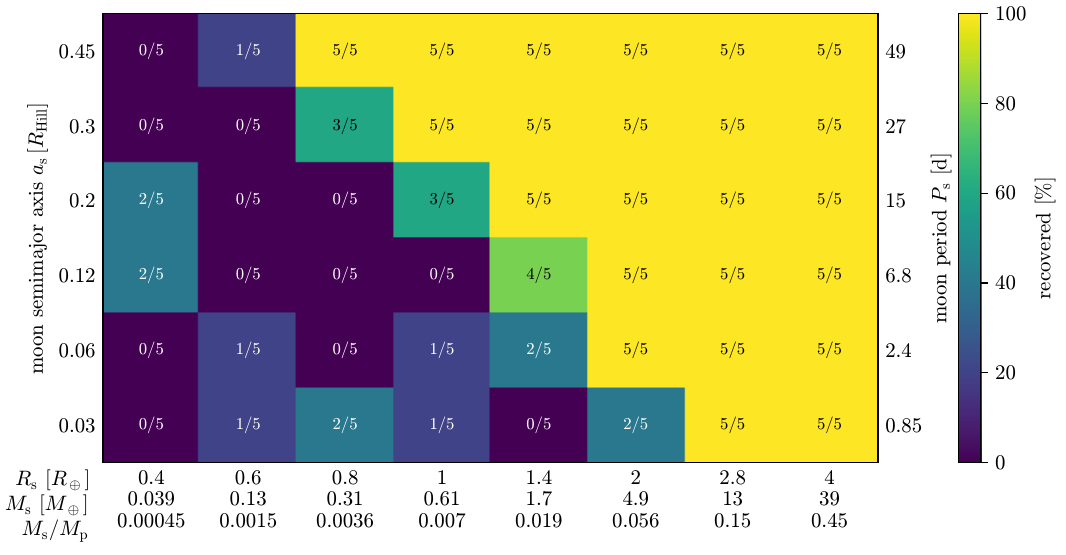}
\caption{Injection--retrieval sensitivity of the first-look search on the
Kepler light curve of PH2~b (Kepler-86~b, $\PB=282.5$\,d, $9.3\,R_\oplus$, five
transits at $29.4\,$min cadence, Sect.~\ref{sec:sensitivity}). Each grid cell
contains five injected satellites on circular, nearly edge-on orbits with
random initial phases. Columns vary the satellite radius $R_{\rm s}$ assuming a
lunar bulk density (corresponding satellite-to-planet mass ratios
$\Ms/\Mp$ are listed along the lower axis). Rows vary the orbital
semimajor axis in units of the planetary Hill radius (left axis) and the
corresponding satellite period (right axis). An injected satellite is scored as
recovered if at least two of six first-look runs (three seeds each at the
$0.95$ and $0.999$ presets) satisfy both $\Delta\ln\Z>3$ and a jackknife
$\Delta\chi^2\ge18$. Cell shading and labels give the recovered fraction per
cell. Isolated low-fraction triggers at $R_{\rm s}<1.4\,R_\oplus$ and small
separations arise from five noisy data segments where moon-free control
injections also trigger. These fractions represent an upper bound on real-world sensitivity, because the injection and retrieval share the same physical transit model.\label{fig:sensitivity}}
\end{figure*}

\subsection{Sensitivity on real Kepler data}\label{sec:sensitivity}

Unlike synthetic white-noise light curves, real space-based photometry contains
correlated stellar variability, spot crossings, and instrumental systematics
that can masquerade as a transiting satellite. To guard against single-epoch
artefacts, our search pipeline augments the Bayes-factor threshold
($\Delta\ln\Z>3$) with a leave-one-epoch-out jackknife test. After removing the
single transit epoch that contributes most to the planet--moon fit, the
remaining transits must still prefer the planet--moon model by at least
$\Delta\chi^2\ge18$. Only light curves that pass both criteria advance to
multi-stage vetting and full orbital characterisation.

We measured the end-to-end sensitivity of this detection pipeline on the
Kepler long-cadence light curve of PH2~b (Kepler-86~b,
Fig.~\ref{fig:sensitivity}). After excising the five observed planetary
transits, we injected 240 synthetic planet--moon systems across a
two-dimensional grid of satellite radius and planet--satellite separation,
detrended each injected light curve
blindly with \textsc{w\={o}tan} \citep{Hippke2019wotan}, and executed six
first-look searches per light curve. The pipeline reliably recovers satellites
of radius $R_{\rm s}\ge2.8\,R_\oplus$ across all orbital separations, and
satellites down to $2.0\,R_\oplus$ at separations beyond $0.06$ Hill radii. At
wide separations ($\gtrsim0.2$ Hill radii), where the satellite's transit dip
separates cleanly from the planetary transit and the reflex transit-timing
variations grow larger, the recovery threshold reaches down to
$0.8$--$1.0\,R_\oplus$. Among 40 moon-free control injections into the same
Kepler light curve, 5 trigger the initial first-look threshold at epochs
coinciding with post-gap instrumental ramps or an unflagged photometric glitch,
and all 40 are subsequently rejected by the automated vetting stages.

\subsection{Total speed-up of an exomoon search}\label{sec:totalcost}

Combining these advances reduces the computational cost of an exomoon search by
more than four orders of magnitude. In native coordinates, obtaining a
reproducible evidence on benchmark C0 requires at least $2.9\times10^9$
likelihood evaluations (Sect.~\ref{sec:native}). At the published throughput
of \textsc{Pandora}~1.3 with \textsc{UltraNest} ($1.4\times10^4$ evaluations
per second including sampler overhead, \citealt{HippkeHeller2022}), these
consume roughly $2\times10^5\,$CPU-seconds per light curve, more than two
CPU-days. The first-look search in vernier coordinates instead reaches
$99.9\,\%$ recall in $1.0\times10^6$ evaluations and $3.3\,$CPU-seconds, a
total speed-up of $6\times10^4$. Of this gain, a factor of $\approx3000$ comes
from the smaller number of evaluations, $\sim 3\times10^9$ for a native fit
versus $10^6$ for a reliable detection. Vernier coordinates make such short
detection runs meaningful, whereas for the same task of a reproducible
evidence they reduce the evaluation count by a factor of 90--190
(Sect.~\ref{sec:efficiency}). The remaining factor of $\approx20$ comes
from the faster single-call evaluation rate of the accelerated photodynamical
model (Sect.~\ref{sec:speed}) and the compiled nested sampler
(Sect.~\ref{sec:sampler}). At the default survey preset of $97.3\,\%$ recall,
a complete search requires just $0.7\,$CPU-seconds per light curve with
white noise, and a median of $6\,$CPU-seconds on real Kepler, K2, and TESS
light curves with a Gaussian-process noise model (Appendix~\ref{app:detectcpu}).
The full characterisation of a flagged candidate takes a median of
$6\,$minutes on one GPU (Appendix~\ref{app:gpufit}, Fig.~\ref{fig:fullfitcost}).

\section{Discussion}\label{sec:discussion}

\subsection{Scope and generalisations}

The derivation of vernier coordinates relies only on the linear barycentric
transit ephemeris and the uniform advance of orbital phase in time. The
transformation therefore applies to any photodynamical forward model,
acting purely on the parameter vector before the model is called, and it
extends directly to more general cases. Equation~(\ref{eq:phase_new}) holds for any subset of integer transit epochs
$E$, so missing or unequally spaced transits merely widen the epoch lever arm
$|E-E_c|$ and tighten the constraint on $r$ (case C9 of Table~\ref{tab:suite}).
Even with only two observed transits, the pair $(\varphi_c,r)$ still decouples
the period comb from the integer orbit count $n$ (case C8). Only for a single
transit does $r$ become undefined, leaving $\Ps$ constrained solely by the
intra-transit and Keplerian envelope. For eccentric satellite orbits, the
exact same transformation applies to the mean anomaly,
$\mathcal{M}_E=\mathcal{M}_c+2\pi(E-E_c)r$, replacing the time of periapsis
passage while leaving the eccentricity $e_{\rm s}$ and argument of periapsis
$\omega_{\rm s}$ untouched. In a system with multiple satellites, each
satellite receives its own vernier triple $(\varphi_c,r,n)$, and their
individual importance weights multiply. For wide-orbit, long-period
satellites, where the period ratio $f=\PB/\Ps$ and thus $n$ is small,
adjacent plateaus differ more noticeably, because $\as$ changes by
$\approx \tfrac23 n^{-1}$ per step and intra-transit motion spans a larger
fraction of the satellite orbit. In that regime, the period comb contains
fewer, broader teeth. The sampling gain is correspondingly modest, but the
transformation and its importance weight remain exact. The same holds if
other planets perturb the transit times by $\delta t_E$. The transit phases of
Eq.~(\ref{eq:phase_new}) then gain a term $\delta t_E\,(n+r)/\PB$, which
shifts adjacent plateaus by $\delta t_E/\PB$ per step in $n$. This is
negligible for $\delta t_E\ll\sigma_\varphi\PB$, about one day for the
example of Sect.~\ref{sec:envelope}, provided that the forward model accounts for
these transit-timing variations, for example through individual transit times.

Vernier coordinates are an instance of a general principle in the design of
Markov chain Monte Carlo and nested-sampling algorithms, which is to
reparametrise a model so that its posterior factorises into weakly coupled coordinates
\citep{Papaspiliopoulos2007}. Here, the stroboscopic observing cadence
naturally separates a tightly measured periodic quantity, the fractional phase
advance $r$ per planetary orbit, from a discrete cycle count $n$ that the
observations barely constrain. Analogous integer-plus-phase decompositions have
been employed to sample the discrete period aliases of exoplanets observed in
only two transits separated by a long data gap \citep{Osborn2022}.
Other fields share this separation of a precisely measured phase from an
unknown integer cycle count. In satellite navigation, the
carrier phase fixes the distance only up to an integer number of wavelengths,
and the Least-squares AMBiguity Decorrelation Adjustment
(LAMBDA) decorrelates these integer ambiguities before searching
for them \citep{Teunissen1995}. Pulsar timing determines the integer number
of rotations between sparse observations \citep{Freire2018}. Two-wavelength
interferometry resolves the integer fringe order with a longer synthetic
wavelength, much like a vernier \citep{Cheng1984}. Super-Nyquist
asteroseismology separates true pulsation frequencies from their aliases
through the barycentric modulation of Kepler's time stamps
\citep{Murphy2013}.
For exomoons, \citet{Heller2016} used the same decomposition to explain the
stroboscopic patterns in planetary transit timing and duration variations. To
our knowledge, it has not previously served as a set of sampling coordinates
for exomoon orbits, where stroboscopic period aliasing is intrinsic to every multi-transit light
curve. Unlike integer ambiguity resolution, which seeks the single correct
integer, we sample all orbit counts with their correct posterior weights.

\subsection{Limitations and astrophysical false positives}\label{sec:limitations}

The recall curves of Sect.~\ref{sec:recall} were calibrated on synthetic light
curves with stationary Gaussian white noise of known amplitude, whereas the
correlated variability and instrumental artefacts of real photometry
(Sect.~\ref{sec:sensitivity}) both reduce sensitivity and generate
false-positive detections.
Vernier coordinates address the sampling problem, but not that of
astrophysical false positives. Across our 18 full characterisations of 17
Kepler and TESS targets with elevated Bayes
factors (Sect.~\ref{sec:fullfitcost}), every apparent detection traced back
to photometric systematics rather than a genuine satellite, namely starspot
crossings
or transit-depth variations absorbed by a satellite on an orbit nearly
perpendicular to the transit chord, planetary transit-timing variations
mimicked by the barycentric reflex wobble of a massive satellite, or a single
disturbed transit epoch. Reliable exomoon claims therefore remain contingent on
strict data-level vetting, including the jackknife of
Sect.~\ref{sec:sensitivity}, comparisons against moon-free control segments of
the same light curve, and cross-validation across detrending methods, before
interpreting a converged characterisation.

\section{Conclusions}\label{sec:conclusions}

Planetary transits sample an exomoon's orbit stroboscopically, once per
planetary revolution, so the photometry tightly constrains the satellite's
fractional phase advance $r$ but only weakly the integer number of completed
revolutions $n$. In period--phase coordinates, this fractures the posterior
into a comb of hundreds of narrow, sheared alias modes that nested samplers
fail to equilibrate even after $\sim 10^9$ likelihood evaluations. Vernier
coordinates $(\varphi_c,r,n)$ line these aliases up as neighbouring likelihood
plateaus, and a closed-form importance weight, equal up to normalisation to the
conditional prior $\pi(r\,|\,n)$, makes the transformation an exact bijection
that preserves the native prior, posterior, and Bayesian evidence. On our
three-transit benchmark, this reduces the evaluation cost of a reproducible
evidence by two orders of magnitude, renders the multimodal period posterior
reproducible across random seeds, and restores convergence even in an
unmodified general-purpose nested sampler. As the transformation precedes the
forward-model call, it applies to any photodynamical code parametrised by
orbital period and phase.

Vernier coordinates also decouple exomoon detection from full orbital
characterisation. A first-look search of $10^6$ likelihood evaluations flags
well-detectable moons with $99.9\,\%$ recall at a false-alarm rate below
$0.3\,\%$, and together with the accelerated forward model and the compiled
nested sampler \textsc{Epimetheus}, it screens a light curve in about three
CPU-seconds instead of days. Characterising a flagged candidate still requires
$\sim 10^9$ evaluations, but now converges to reproducible posteriors. In real
photometry, the limiting factor is therefore the astrophysical and
instrumental noise that can mimic transiting moons, which calls for the
data-level vetting described in Sect.~\ref{sec:limitations}.

Periodic processes are ubiquitous in nature, and many modern codes in physics
and beyond model periodic phenomena that are sampled at discrete times, so we
expect the method presented here to enable noticeable speed-ups in such
software as well.

\begin{acknowledgements}
AI was used to derive the solution (Anthropic Claude Opus 5.5, Fable 5.1, and OpenAI Astra 6.0) and to draft much of the text (Google Gemini Argon 4.0). R.~Heller acknowledges support from the German Aerospace Agency (Deutsches Zentrum f{\"u}r Luft- und Raumfahrt) under PLATO Data Center grants 50OO1501 and 50OP1902.
Software: Pandora \citep{HippkeHeller2022}, Epimetheus (this work),
UltraNest \citep{Buchner2021}, dynesty \citep{Speagle2020},
PolyChord \citep{Handley2015}, w\={o}tan \citep{Hippke2019wotan}, NumPy,
Numba, Matplotlib.
\end{acknowledgements}

\bibliographystyle{aa}
\bibliography{references}

\begin{appendix}

\section{Derivation of the exact prior}\label{app:prior}

This appendix derives the transformed prior and the importance weight
summarised in Sect.~\ref{sec:prior}, sets the bounds of the integer orbit
count, discusses priors placed directly on the vernier coordinates, and lists
the prior ranges of our benchmark fits.

\subsection{Jacobian and the transformed prior}

For a given integer
$n$ and fixed planetary parameters $(\PB,T_0)$, the continuous map
$(r,\varphi_c)\mapsto(\Ps,\tau)$ has partial derivatives
\begin{equation}
  \frac{\partial\Ps}{\partial r} = -\frac{\PB}{f^2}, \quad
  \frac{\partial\Ps}{\partial\varphi_c} = 0, \quad
  \frac{\partial\tau}{\partial\varphi_c} = -1 .
\end{equation}
This Jacobian matrix is triangular ($\partial\Ps/\partial\varphi_c=0$), so its off-diagonal shear $\partial\tau/\partial r=t_{\rm mid}(E_c)/\PB$ does not enter the determinant, which yields $|\det J|=\PB/f^2=\Ps^2/\PB$. The parameters $\PB$ and $T_0$ enter $t_{\rm mid}(E_c)$ but are not themselves transformed, and therefore introduce no additional Jacobian factor.

Multiplying the native uniform prior by $|\det J|$ gives the joint density of
Eq.~(\ref{eq:prior_new}). This density is properly normalised over $f=n+r$, since
\begin{equation}
  \sum_n\int_0^1\dd r\,\frac{\PB}{\Pmax}\,\frac{1}{(n+r)^2}
  = \frac{\PB}{\Pmax}\int_{\PB/\Pmax}^\infty \frac{\dd f}{f^2} = 1 .
  \label{eq:norm}
\end{equation}
For every integer
$n$ whose interval $[n,n+1)$ lies entirely inside the prior support
($\PB/n\le\Pmax$), integrating Eq.~(\ref{eq:prior_new}) over
$(\varphi_c,r)\in[0,1)^2$ gives the marginal prior on the orbit count,
\begin{equation}
  \pi(n\,|\,\PB) = \frac{\PB}{\Pmax}\left(\frac1n-\frac1{n+1}\right),
  \label{eq:prior_n}
\end{equation}
and dividing Eq.~(\ref{eq:prior_new}) by Eq.~(\ref{eq:prior_n}) gives
the conditional prior on the fractional advance at fixed $n$,
\begin{equation}
  \pi(r\,|\,n) = \frac{n(n+1)}{(n+r)^2}, \qquad 0\le r<1 .
  \label{eq:prior_r}
\end{equation}

\subsection{Proposal distribution and importance weight}

The cumulative inversion of the proposal $q(n)$ of Eq.~(\ref{eq:q}) defines
$n(u_n)$ as the smallest integer whose cumulative probability under $q$
exceeds $u_n$. With $q(n)$ proportional to the marginal prior of
Eq.~(\ref{eq:prior_n}), this proposal allocates hypercube volume to each
integer $n$ in exact proportion to its native prior mass, and the importance
weight of Eq.~(\ref{eq:weight}) absorbs the remaining factor of the prior,
which is the conditional prior of Eq.~(\ref{eq:prior_r}). Integrating
$\Lik'(\bm u)$ of Eq.~(\ref{eq:Lprime}) over the unit hypercube recovers the
exact native Bayesian evidence, since
\begin{multline}
  \Z' = \int\Lik'(\bm u)\,\dd\bm u
      = \sum_n q(n)\iint w\,\Lik\;\dd r\,\dd\varphi_c \\
      = \sum_n \iint \pi\,\Lik\;\dd r\,\dd\varphi_c
      = \int\pi(\bm\theta)\,\Lik(\bm\theta)\,\dd\bm\theta = \Z .
\end{multline}
Mapping the weighted posterior samples back through
Eq.~(\ref{eq:inverse}) likewise reproduces the exact native posterior
distribution, up to the negligible truncation of $n$ at $n_{\max}$ quantified
in Appendix~\ref{app:bounds}.

The $r$-dependent factor $n(n+1)/(n+r)^2$ of the weight is bounded between
$n/(n+1)$ and $(n+1)/n$, which yields the flatness quoted in
Sect.~\ref{sec:prior}. Adding $\ln w$ therefore introduces only a weak, nearly
linear tilt across $r\in[0,1)$, without creating structure on the narrow scale
$\sigma_r$ or disturbing the alignment of adjacent plateaus in
$(\varphi_c,r)$.

One could avoid the importance weight entirely by inverting the conditional
prior of Eq.~(\ref{eq:prior_r}) directly via
$r=u_r\,n/(n+1-u_r)$. Under that conditional map, however, a
fixed hypercube coordinate $u_r$ maps to a physical value $r$ that is
shifted from $u_r$ by $\simeq -u_r(1-u_r)/n$ and drifts between
adjacent orbit counts $n$ and $n+1$ by $\simeq u_r(1-u_r)/n^2$. While
this drift is harmless for $n\gtrsim 10$, it becomes comparable to the plateau
width $\sigma_r$ for the small orbit counts $n$ of wide-orbit satellites.
Our importance-weighted formulation avoids this drift altogether, keeping
$r=u_r$ identical across all $n$ by construction.

\subsection{Bounds on the integer orbit count}\label{app:bounds}

Normalising the discrete proposal $q(n)$ requires finite lower and upper bounds
$n_{\min}$ and $n_{\max}$. We set the lower bound to
$n_{\min}=\lfloor\PB^{\min}/\Pmax\rfloor$, the smallest orbit count compatible
with $\Ps\le\Pmax$, where $\PB^{\min}$ is the lower edge
of the planetary period prior. Any point on the $n_{\min}$ plateau for which
 the sampled $\PB$ gives $\Ps=\PB/(n_{\min}+r)>\Pmax$ violates the period
prior and receives $w=0$ point by point.

We set the upper bound to $n_{\max}=\lceil\PB^{\max}/P_{\rm lo}\rceil$, where
$P_{\rm lo}$ is a cutoff period below which any satellite in the prior volume
orbits inside the planet's physical radius. The contact period, at which
$\as=r_{\rm p}+r_{\rm s}$, grows as $R_\star^{3/2}$, so we evaluate it at the
smallest $R_\star$ and $r_{\rm p}+r_{\rm s}$ and the largest masses of the prior
volume and set $P_{\rm lo}$ to $0.6$ times this value. The forward model removes such unphysical satellites from the transit calculation, so their likelihood is
identical to that of the planet-only model, $\Lik_{\rm planet}$. The truncated
part of the prior, with prior mass $F=P_{\rm lo}/\Pmax$ for a uniform period
prior, therefore contributes exactly $F\,\Z_{\rm planet}$ to the evidence. We
add this term after the planet-only fit, together with posterior draws for the
truncated region, which combine the planet-only posterior with prior draws of
the satellite parameters. Whenever the data favour a satellite, this
contribution is negligible (a relative $4\times10^{-62}$ of the evidence in our
benchmark system), and it vanishes identically if the native period prior is
defined on $[P_{\rm lo},\Pmax]$ from the outset. If the whole period prior lies
below $P_{\rm lo}$, the implementation samples in native coordinates.

\subsection{Alternative period priors}\label{sec:altprior}

The weight also makes explicit which prior one would be adopting without
it. Setting $w\equiv 1$ in Eq.~(\ref{eq:Lprime}) corresponds to adopting a
modified prior on the satellite period with density
$q\big(n(\Ps)\big)\,\PB/\Ps^2$. When $q(n)$ follows Eq.~(\ref{eq:q}), this
prior is globally uniform in $\Ps$ up to a mild sawtooth modulation of relative
amplitude $\sim 1/n$ across each tooth. When $q(n)$ is instead chosen uniform in
$n$, the implied period prior scales as $\Ps^{-2}$, which corresponds to a
uniform prior on the period ratio $f=\PB/\Ps$. Although a uniform prior in
orbit count is physically well motivated in its own right, changing the prior
alters both the Bayesian evidence and the marginal distribution of $\Ps$. We
therefore retain the exact importance weight $w$ of Eq.~(\ref{eq:weight})
throughout this paper so that all results remain directly comparable to
analyses in the native coordinates.

\subsection{Prior ranges of the benchmark fits}\label{app:benchpriors}

The fits of benchmark C0 in Sect.~\ref{sec:results} use independent uniform
priors on all 15 model parameters. For the star
and planet, the prior ranges are $R_\star\in[0.4,1.2]\,R_\odot$,
$\PB\in[360.25,370.25]$\,d, $a_{\rm B}\in[210,220]$,
$r_{\rm p}\in[0.07,0.11]$, $b\in[0,1]$, $T_0\in[-0.05,0.05]$\,d around the
injected epoch, $M_{\rm p}\in[1.5,2.5]\times10^{27}$\,kg, and
$q_1,q_2\in[0,1]$ \citep{Kipping2013}. For the satellite, the uniform prior
ranges are $r_{\rm s}\in[0.01,0.07]$, $\Ps\in(0,50]$\,d, $\tau\in[0,1)$,
$\Omega_{\rm s}\in[0^\circ,180^\circ)$, $i_{\rm s}\in[0^\circ,180^\circ]$, and
$M_{\rm s}\in[0,10^{27}]$\,kg.

\section{Residual symmetries in detail}\label{app:symmetries}

This appendix details the two discrete symmetries summarised in
Sect.~\ref{sec:symmetries}, the artificial node--phase seam, which we remove
analytically, and the physical sky-projection mirror symmetry.

\subsection{The node--phase double cover}
The sky-plane projection of a circular satellite orbit is invariant under the
simultaneous half-turn shift
$(\Omega_{\rm s},2\pi\varphi)\to(\Omega_{\rm s}+\pi,\,2\pi\varphi+\pi)$, which
flips the sign of the orbital unit vector twice. To make the parametrisation
unique, conventional priors restrict the ascending node to
$\Omega_{\rm s}\in[0^\circ,180^\circ)$ while keeping $\varphi\in[0,1)$.
However, if the true orbit has $\Omega_{\rm s}\approx 0^\circ\equiv 180^\circ$,
this hard boundary slices the posterior mode in two, with one half near
$\Omega_{\rm s}\gtrsim 0^\circ$ at phase $\varphi_c$ and the other near
$\Omega_{\rm s}\lesssim 180^\circ$ at the shifted phase
$\varphi_c+\tfrac12\pmod 1$. A sampler on $[0^\circ,180^\circ)$ perceives these
two halves as disconnected modes separated by half the hypercube in phase. To
eliminate this artificial seam, we expand the sampled domain to the periodic
circle $\Omega_{\rm s}\in[0^\circ,360^\circ)$ alongside the periodic phase
$\varphi_c\in[0,1)$. This double cover represents every physical orbit twice
with equal prior density and leaves the Bayesian evidence unchanged, because
\begin{equation}
  \Z = \frac{1}{180^\circ}\int_0^{180^\circ}\!\!\dd\Omega_{\rm s}\!\int\!\dd\varphi\,\pi\Lik
     = \frac{1}{360^\circ}\int_0^{360^\circ}\!\!\dd\Omega_{\rm s}\!\int\!\dd\varphi\,\pi\Lik .
\end{equation}
Both images of every posterior mode now lie smoothly in the interior of the
periodic torus, and any partition of sample weight between the two copies
carries no physical significance. After sampling, we fold all posterior draws
back to the canonical domain $\Omega_{\rm s}\in[0^\circ,180^\circ)$ by sending
$\Omega_{\rm s}\to\Omega_{\rm s}-180^\circ$ and $\tau\to\tau+\tfrac12\pmod 1$
whenever $\Omega_{\rm s}\ge 180^\circ$. The half-turn shift in phase is a
symmetry of circular orbits only. The light curve of an eccentric orbit is
instead invariant under $(\Omega_{\rm s},\omega_{\rm s})\to(\Omega_{\rm s}+\pi,
\omega_{\rm s}+\pi)$ at fixed $\tau$, and a fixed or non-uniform phase prior is
not preserved by the shift. The implementation therefore applies the double
cover only to circular orbits with a uniform phase prior, and otherwise samples
$\Omega_{\rm s}$ on its native range.

\subsection{The sky-projection mirror symmetry}
For a nearly edge-on satellite orbit ($i_{\rm s}\approx 90^\circ$), the
sky-projected separation along the transit chord is
$x_{\rm s}=\as\cos(2\pi\varphi)\cos\Omega_{\rm s}$, so the phases
$\varphi_E$ and $-\varphi_E\pmod 1$ produce the same instantaneous
sky-projected separation from the planet at mid-transit
(Sect.~\ref{sec:single}). Only the satellite's motion during the transit and
mutual planet--satellite eclipses break this mirror symmetry. The mirrored solutions share the same fractional advance scale $r$. They therefore produce at most a few broad, well-separated modes in $(\varphi_c,r)$ of
comparable width, which nested samplers resolve without difficulty.

\section{Accelerated forward model}\label{app:speed}

This appendix describes the three groups of changes to the \textsc{Pandora}
forward model and likelihood summarised in Sect.~\ref{sec:speed}, namely exact
analytic flux evaluations, the culling of orbital calculations that cannot
alter the transit light curve, and the restriction of the log-likelihood
summation to in-transit cadences. Throughout this appendix, all lengths are
expressed in units of the stellar radius $R_\star$, and $e_{\rm s}$ denotes
the eccentricity of the satellite orbit.

\subsection{Analytic flux calculation}

During a mutual planet--satellite
eclipse across the stellar disk, the occluded flux depends on the area common
to the three overlapping circles of the star, the planet, and the satellite. Earlier
versions of \textsc{Pandora} approximated this three-circle intersection on a discrete pixel
raster. We now evaluate it analytically via Green's theorem as a sum of
circular segments and an interior vertex polygon \citep{circle}.
Eliminating the pixel grid accelerates eclipse cadences and shifts the computed
flux by up to $4.4\,$ppm toward the exact geometric value.

Rather than evaluating complete elliptic
integrals \citep{MandelAgol2002}, we compute the limb-darkened stellar
occultation flux with a fast elementary series \citep{ElementarySeries}.

\subsection{Culling of redundant computations}

\subsubsection{Culled orbits}
Outside of transit, neither the planet nor the
satellite overlaps the stellar disk, so the normalised model flux is identically
unity. We therefore evaluate the satellite's Keplerian orbit, the stellar
occultations, and the mutual eclipses only at cadences where at least one body
can touch the stellar limb. Let $x_{\rm B}$ denote the sky-projected
coordinate of the planet--satellite barycentre along the transit chord,
measured from the stellar centre in units where $|x_{\rm B}|=1$ at the
stellar limb. A threshold on $|x_{\rm B}|$ alone suffices to rule out transits, because the full sky-plane distance of the barycentre from the stellar centre is bounded below by $|x_{\rm B}|$. Around this
barycentre, the planet and satellite excursion never exceeds $\as(1+e_{\rm s})$.
Since the planet or the satellite dims the star only when
its centre lies within $1+r_{\rm p}$ or $1+r_{\rm s}$ of the stellar centre, and since mutual eclipses
alter the flux only when the satellite itself is on the stellar disk, neither
body can transit whenever
\begin{equation}
  |x_{\rm B}| \;\geq\; \mathrm{reach} \;=\; 1 + \max(r_\mathrm{p}, r_\mathrm{s}) + \as\,(1+e_{\rm s}) + \epsilon ,
  \label{eq:reach}
\end{equation}
where $\epsilon = 10^{-6}$ guards against floating-point round-off. For all
cadences satisfying Eq.~(\ref{eq:reach}), we set the flux to unity without
evaluating the satellite orbit.

\subsubsection{Binary-search windows}
Even with orbit culling in place, a naive
implementation still evaluates $x_{\rm B}$ at all $N_{\rm d}$ time stamps
of the light curve merely to test Eq.~(\ref{eq:reach}). On a continuous
four-year light curve, this linear scan across out-of-transit cadences costs
far more than evaluating the photodynamical model inside the few transit
windows. Near the transit of epoch $E$, however, the barycentre crosses the
stellar disk linearly in time according to
$x_{\rm B}(t) = 2\,\big[t - t_{\rm mid}(E)\big]/T_{\rm d}$, where $t_{\rm mid}(E)$ is given by
Eq.~(\ref{eq:tmid}) and $T_{\rm d} = (\PB/\pi)\arcsin(1/a_{\rm B})$ is the
equatorial barycentric transit duration. The spatial culling threshold of
Eq.~(\ref{eq:reach}) therefore maps directly onto a time window around each mid-transit time $t_{\rm mid}(E)$,
\begin{equation}
  |t - t_{\rm mid}(E)| \;<\; \mathrm{reach}\cdot\frac{T_{\rm d}}{2} ,
\end{equation}
whose bounding cadence indices we locate by binary search in
$\mathcal{O}(\log N_{\rm d})$ operations. Within the located index range, we
repeat the exact test on $|x_{\rm B}|$. With a safety margin of $10^{-6}\,T_{\rm d}$ on each side of the search window, the selected cadences are the same
as in a full-array scan, and the log-likelihood agrees with it to floating-point
round-off ($\lesssim 10^{-14}$ relative). While this logarithmic window lookup changes the run time by only
$1$--$3\,\%$ on pre-cut transit segments, it yields a major speed-up on
continuous light curves.

\subsubsection{Orbit loop without sky-plane coordinates}
Within each active transit
window, the orbital loop normally computes and stores both the full sky-plane
coordinates of the planet and satellite and their radial distances
$z_\mathrm{p}$ and $z_\mathrm{s}$ from the stellar centre. The full sky-plane
coordinates are required only to evaluate mutual planet--satellite eclipses.
Stellar occultations depend solely on the radial distances $z_\mathrm{p}$ and
$z_\mathrm{s}$. For a circular satellite orbit, the sky-projected separation
between planet and satellite is $d = \as\,|\mathbf{v}|$, where the projected
orbital unit vector $\mathbf{v}$ satisfies
$|\mathbf{v}|^2 = \cos^2 (2\pi\varphi) + \sin^2 (2\pi\varphi)\,\cos^2 i_\mathrm{s}\ge\cos^2 i_\mathrm{s}$
at every orbital phase $\varphi$. The planet--satellite separation therefore
never falls below $\as|\cos i_\mathrm{s}|$, and mutual eclipses are
geometrically impossible whenever
\begin{equation}
  \as\,|\cos i_\mathrm{s}| \;>\; r_\mathrm{p} + r_\mathrm{s} .
\end{equation}
We evaluate this condition (with a small round-off margin, and with $\as$
replaced by periapsis distance $\as(1-e_{\rm s})$ for eccentric orbits) once
per likelihood call. When it holds, the orbital loop computes and writes only
$z_\mathrm{p}$ and $z_\mathrm{s}$, bypassing the mutual-eclipse branch
entirely.

\subsection{Sparse likelihood evaluation}

The nested sampler requires the Gaussian log-likelihood of the complete light
curve, $\ln\Lik = -\chi^2/2$, where $\chi^2$ sums the squared,
uncertainty-weighted residuals over all $N_{\rm d}$ cadences. Outside the active
transit windows, the model flux is identically unity, so the residual at every
out-of-transit cadence equals that of a constant unit-flux baseline and is
independent of the model parameters $\bm\theta$. We therefore pre-compute the
baseline sum $\chi^2_\mathrm{flat}$ across the entire light curve once when the
data are loaded. During sampling, we evaluate the transit model only inside the
active windows and update $\chi^2$ incrementally as
\begin{equation}
  \chi^2 \;=\; \chi^2_\mathrm{flat} \;+\; \sum_{\mathrm{in\ windows}} \left(\Delta\chi^2_\mathrm{model} - \Delta\chi^2_\mathrm{flat}\right),
\end{equation}
where each in-window cadence contributes the difference between its squared
residual under the transit model and its pre-computed flat-model residual.
Out-of-transit cadences enter every likelihood evaluation through the constant
$\chi^2_\mathrm{flat}$ and are never revisited during the fit.

\section{Sampler overheads and convergence checks}\label{app:sampler}

This appendix documents the sampler overheads that motivated
\textsc{Epimetheus} (Sect.~\ref{sec:sampler}), its proposal scheme and
parallelisation, its automated convergence checks, and its validation.

\subsection{Overhead of existing samplers}\label{sec:overhead}

Although \textsc{Pandora} provides built-in interfaces and tutorials for
\textsc{UltraNest}, \textsc{dynesty}, and \textsc{PolyChord}, all of these
packages spend substantially more time per proposal in their own Python
bookkeeping than in the \textsc{Pandora}~2.0 likelihood.
Profiling \textsc{UltraNest}'s region-constrained slice sampler reveals roughly
$25\,\mu$s of internal overhead per likelihood call. Its step sampler proposes
one point at a time, executing 20--30 Python and NumPy operations on small
arrays at each step, while its HDF5 point store adds $\sim 4\,\mu$s and the
user-side prior transform and coordinate conversion add another $\sim 5\,\mu$s.
Even if the forward model took zero time, this $\sim 34\,\mu$s per-call overhead
would cap \textsc{UltraNest} at fewer than $4\times10^4$ evaluations per second
per core. (\textsc{UltraNest}'s population slice samplers amortise this overhead
across point batches to $5$--$20\,\mu$s per call, but their chains mixed poorly
on our exomoon posteriors.) Similarly, we measure per-call overheads of
$20$--$35\,\mu$s in \textsc{dynesty} and $5$--$10\,\mu$s in \textsc{PolyChord}
via Python callbacks. By Amdahl's law, this sampler overhead bounds the
achievable speed-up. With the likelihood at no more than $19\,\%$ of the
wall-clock time of our \textsc{UltraNest} fits, at least $81\,\%$ of the time
is spent not in the physics but in the interpreter, in the Python and NumPy
bookkeeping that the sampler executes for every proposal.

\subsection{Proposals, parallelisation, and convergence checks}

Algorithmically, \textsc{Epimetheus} combines
nested sampling \citep{Skilling2006}, stepping-out and shrinking slice sampling
\citep{Neal2003}, and proposal directions constructed from differences between
live points, as in ensemble slice sampling \citep{Karamanis2021} and
\textsc{PolyChord} \citep{Handley2015}, all of which are standard and well
tested. At each nested-sampling iteration, \textsc{Epimetheus} generates a replacement
live point via a fixed-threshold slice-sampling chain. Each slice step chooses
its direction vector as the difference between a randomly selected live point
and one of its four nearest live-point neighbours. This reference pair is drawn independently of the chain's current position. The proposal direction therefore adapts to local mode geometry while leaving the constrained prior strictly
invariant. Multi-core parallelism is achieved without per-iteration
synchronisation by executing independent single-core runs in parallel and
merging their dead-point streams into a single composite run with the summed
live-point count \citep{Higson2018}.

For full orbital characterisations, \textsc{Epimetheus} verifies its own
convergence automatically. Alongside the primary ensemble of runs, it executes
a companion ensemble with half the slice-chain length and continues launching
runs until both the combined evidence uncertainty and the split-half posterior
discrepancy fall below preset tolerances. If the half-length and full-length
ensembles disagree, if the run-to-run evidence scatter exceeds the statistical
expectation, or if individual runs uncover a substantially higher likelihood,
\textsc{Epimetheus} automatically doubles the chain length or the number of
live points. Like all nested samplers, \textsc{Epimetheus} assumes that
distinct points do not share exactly the same likelihood. On a likelihood
plateau holding a fraction $f$ of the prior volume, the evidence is biased high
by about $-f-\ln(1-f)$ \citep{Fowlie2021}. \textsc{Epimetheus} handles the
zero-likelihood plateau outside the prior exactly, by rejection sampling of the
initial live points, and flags any other exact ties. Our photodynamical fits
have no such ties, because the planetary parameters are always free.
We validated \textsc{Epimetheus} against analytical test functions
with known evidence, across the 12 synthetic planet--moon systems of
Table~\ref{tab:suite}, and through simulation-based calibration across more than
500 independent fits. Across all suites save one deliberately pathological
analytical variant, the recovered $\ln\Z$ is accurate to within
$\lesssim 0.13$ natural units of information (nats).

\section{Cost of a full characterisation}\label{app:fullfit}

This appendix itemises the evaluation budget of a full characterisation
summarised in Sect.~\ref{sec:fullfitcost}. We tally all likelihood evaluations
expended by \textsc{Epimetheus} across its full self-checking protocol
(Appendix~\ref{app:sampler}), which comprises the primary ensemble of runs,
the companion half-chain-length diagnostic runs, and any runs terminated when
the convergence criteria are met. All counts below refer to the
16-coordinate planet--moon model, which dominates the computational budget.

\subsection{Synthetic systems}
At the high-accuracy setting ($1000$ live points
per run), a complete self-checked planet--moon fit across the 12 synthetic
systems of Table~\ref{tab:suite} requires a mean of $0.94\times10^9$ likelihood
evaluations (median $0.75\times10^9$, range $0.27$--$2.7\times10^9$). Repeating
the full fit of benchmark C0 across ten independent random seeds yields a
median of $0.62\times10^9$ evaluations (range $0.49$--$2.0\times10^9$),
measuring the intrinsic stochasticity of the stopping criterion. By comparison,
a full nested-sampling fit of the unimodal planet-only model on the same suite
requires a mean of $0.17\times10^9$ evaluations.

\subsection{Real Kepler and TESS targets}
We also executed 18 full planet--moon
characterisations across 17 real Kepler and TESS systems at medium accuracy
(fitting one target under two different detrending windows). Across all 18
fits, the evaluation count averages $3.1\times10^9$ (median $2.3\times10^9$,
range $0.24$--$8.3\times10^9$), but bifurcates sharply according to whether the
posterior converges cleanly. The 8 fits that satisfied all convergence checks
required $0.24$--$2.2\times10^9$ evaluations (mean $0.75\times10^9$, median
$0.47\times10^9$). The remaining 10 fits encountered complex multimodal
posteriors driven by instrumental or astrophysical systematics in the photometry
(Sect.~\ref{sec:limitations}). \textsc{Epimetheus} automatically doubled
their live-point counts and continued sampling until reaching its stall or
maximum-run cap at $1.7$--$8.3\times10^9$ evaluations (mean and median
$5.0\times10^9$).

\subsection{Origin of the overhead}
The thirtyfold difference to a single reproducible run on C0 arises because,
at high accuracy, a full characterisation merges at least 16 independent
$1000$-live-point runs alongside a companion suite of half-chain-length runs,
continuing until the combined evidence uncertainty falls below $0.1\,$nats and
the split-half posteriors agree across all parameters.

\section{\texorpdfstring{First-look cost on real light curves}{First-look cost on real light curves}}\label{app:detectcpu}

\begin{figure}[t]
\centering
\includegraphics{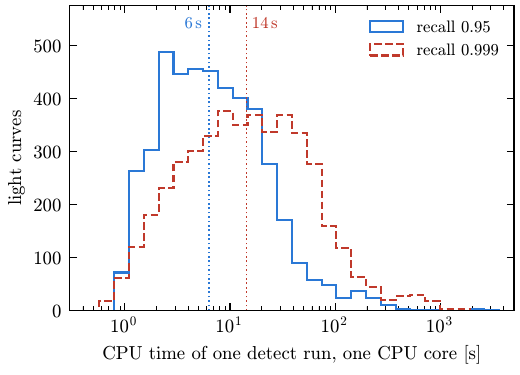}
\caption{CPU time of a single first-look run in 4434 searches of real
Kepler, K2, and TESS light curves with a Gaussian-process noise model, scaled
to one otherwise idle core (Appendix~\ref{app:detectcpu}). Blue (solid) and red
(dashed): the $0.95$ and $0.999$ recall presets, each the mean over the three
seeds of a search. Dotted lines mark their medians of $6$ and
$14\,$CPU-s.\label{fig:detectcpu}}
\end{figure}

The CPU times in Sect.~\ref{sec:recall} refer to synthetic light curves with
white noise. To measure the cost on real photometry, we searched 4021 Kepler,
K2, and TESS planet candidates (4434 searches, including repeats with wider
priors). The likelihood included a simultaneous Gaussian-process model of the
stellar variability, fitted beforehand outside the transits. Each search
comprised six runs, three random seeds each at the $0.95$ and $0.999$ recall
presets. The light curves contain a median of 7132 cadences around the transits
(10--90\,\%: 934--37\,017), supersampled five times at cadences of $10\,$min
and longer.

The searches shared one 32-thread machine, with four threads per run and
several runs at a time, which inflates the recorded CPU time. We therefore
repeated one run of each of ten randomly chosen searches on a single otherwise
idle core, with the same code, data, and random seed; the Bayes factors agree
to two decimals. The ratio of idle to recorded CPU time grows with the
number of cadences $N$, from $0.09$--$0.23$ below 3300 cadences to
$0.34$--$0.47$ above 10\,000. Figure~\ref{fig:detectcpu} shows the recorded
times scaled by a fit linear in $\log_{10}N$ to these ten ratios, held
constant outside the calibrated range of 513--39\,524 cadences. The scatter of
the ratios about the fit corresponds to about $20\,\%$ per light curve. The
calibration runs used the $0.95$ preset; the same scaling is applied to the
$0.999$ preset.

A single run takes a median of $6\,$CPU-s at the $0.95$ preset (10--90\,\%:
2--30\,s) and $14\,$CPU-s at the $0.999$ preset (2--82\,s). These are about nine
and four times the white-noise values of Sect.~\ref{sec:recall} ($0.7$ and
$3.3\,$s). For the 1264 Kepler and K2 light curves searched with the standard
priors, one run averages $5.6$ and $13\,$CPU-s, or $1.6$ and $3.7\,$CPU-hours
per thousand light curves.
Real light curves have more cadences, require the Gaussian-process likelihood,
and needed about twice as many evaluations: $0.40$--$0.61\times10^6$ per run in
the ten repeated $0.95$ runs, against $0.22\times10^6$ on white noise. Averaged
over the six runs of a search, the tail above $100\,$s consists of 206 searches
with a median of $51\,000$ cadences;
the eight slowest, at more than $1000\,$s per run (up to $1.3\,$h), have
$4$--$5\times10^5$ cadences each. One run of every search takes $41\,$CPU-hours
in total, and all 4434 complete six-run searches take about
$240\,$CPU-hours.

\section{\texorpdfstring{Full characterisations of real candidates on a GPU}{Full characterisations of real candidates on a GPU}}\label{app:gpufit}

\begin{figure}
\centering
\includegraphics{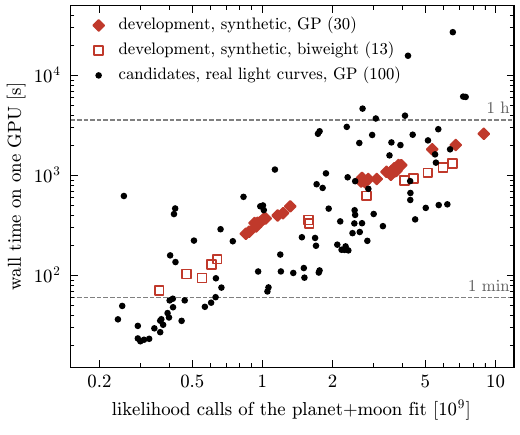}
\caption{Wall time of the planet--moon fit on one GPU against its
likelihood evaluations. Black: the 100 most promising candidates of the
first-look search on real light curves, with a simultaneous Gaussian-process
noise model. Red: the 43 fits on the GPU made during the development of this
work, on synthetic light curves with Gaussian-process noise, fitted with the
Gaussian-process model (diamonds) or after a biweight detrending with white
noise (open squares). The concurrent planet-only fit on the CPU and the
check of the Gaussian-process hyperparameters are not
included.\label{fig:fullfitcost}}
\end{figure}

During the development of this work we made 631 planet--moon fits with a
recorded evaluation count, 574 of them on synthetic light curves (the test
suite of Table~\ref{tab:suite} and its variants, the simulation-based
calibration, and an ensemble with Gaussian-process noise) and 57 on real
Kepler light curves with injected signals. They required a median of
$0.68\times10^9$ evaluations (10--90\,\%: $0.19$--$2.8\times10^9$). The 43 of
them that ran on the GPU (Fig.~\ref{fig:fullfitcost}, red) share one light
curve length, so their wall time is proportional to the number of
evaluations: $0.32\,\mu$s per evaluation with the Gaussian-process model and
$0.21\,\mu$s with white noise.

To measure the cost on real data, we characterised the 100 most promising
candidates of the first-look search on real light curves
(Appendix~\ref{app:detectcpu}): flagged searches with
$3\le\Delta\ln\Z\le300$, ranked by the fewest failed vetting checks and then
by $\Delta\ln\Z$. Each characterisation used the GPU implementation of the
likelihood and of \textsc{Epimetheus} in \textsc{Pandora}, the same
simultaneous Gaussian-process noise model, the medium accuracy setting capped
at 1000 live points, 48 runs, and 128 slice steps per replacement, the
planet-only fit on eight CPU threads in parallel, and a final check of the
Gaussian-process hyperparameters for both models. The 100 candidates were
split evenly between two computers, each with one NVIDIA RTX~5060 GPU.

A characterisation took a median of $6\,$minutes (10--90\,\%:
$0.8$--$50\,$minutes, longest $7.6\,$hours for a TESS light curve with 62\,509
cadences) and a median of $1.7\times10^9$ evaluations of the planet--moon
model. 54 of the 100 fits stopped at one of the caps before passing all
convergence checks. The planet--moon fit alone cost $0.06$--$4\,\mu$s per
evaluation (median $0.15\,\mu$s; Fig.~\ref{fig:fullfitcost}), growing with
the number of cadences of the light curve. The planet-only fit on the CPU was slower than the planet--moon fit
on the GPU in seven cases (by up to 78 minutes); the hyperparameter check took a median
of $14\,$s, but up to $2.9\,$hours where it refitted the planet-only model on
the CPU of a computer shared with other jobs. All 100 characterisations
together took $42\,$GPU-hours. On the CPU (16 cores of an AMD Ryzen~9 7950X),
we estimate these fits to take three to five times longer: per likelihood
evaluation with the Gaussian-process model, the GPU is about nine times faster
than all 16 cores, and complete fits with white noise ran three to five times
faster on the GPU than on the CPU.

\section{Full corner plots of the HH22 system}\label{app:corners}

\begin{figure*}
\centering
\includegraphics{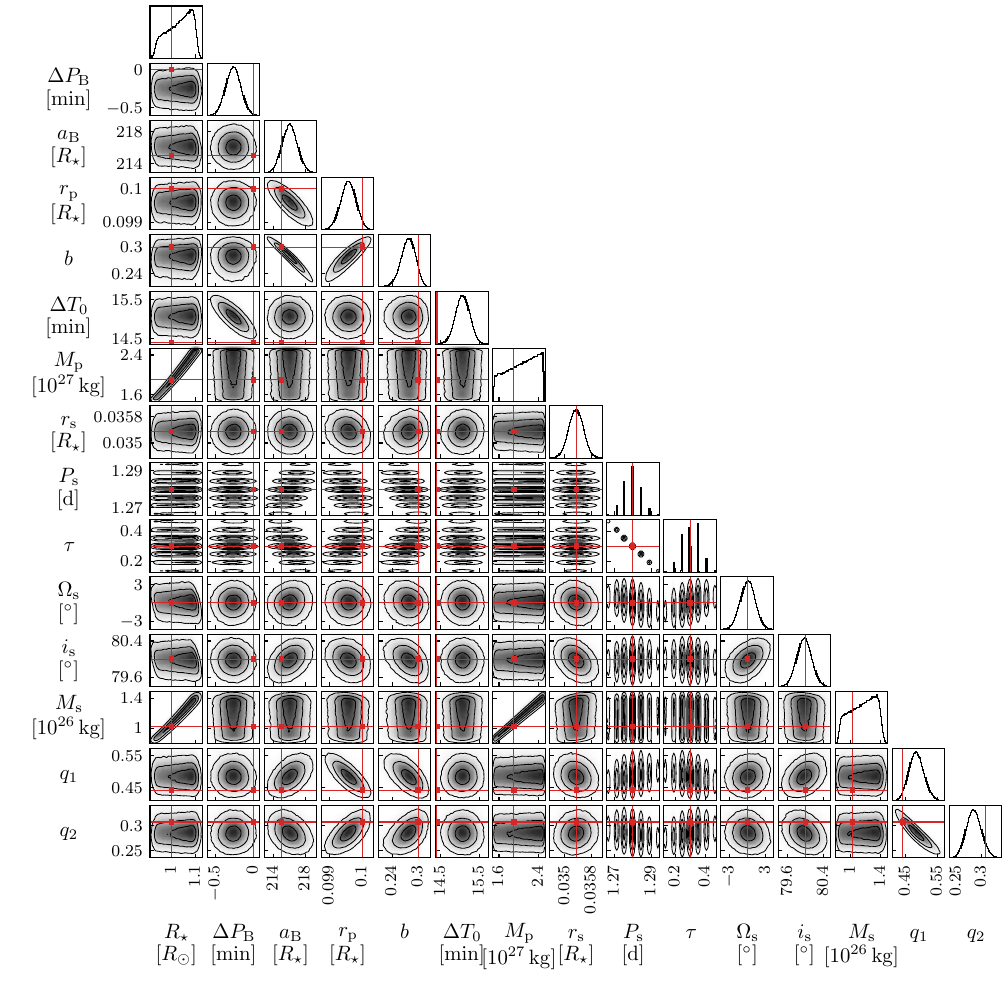}
\caption{Complete 15-parameter posterior of the HH22 system mapped back to
the native coordinates. Red lines mark the injected truth. Contours enclose
$39.3\,\%$, $86.5\,\%$, and $98.9\,\%$ of the smoothed two-dimensional density,
and greyscale shading scales with the square root of the posterior density. As
in Fig.~\ref{fig:corner_compare}, the node--phase double cover is folded into
the canonical domain and periodic phase coordinates are centred on their
circular means.\label{fig:corner_native_full}}
\end{figure*}

\begin{figure*}
\centering
\includegraphics[width=\textwidth]{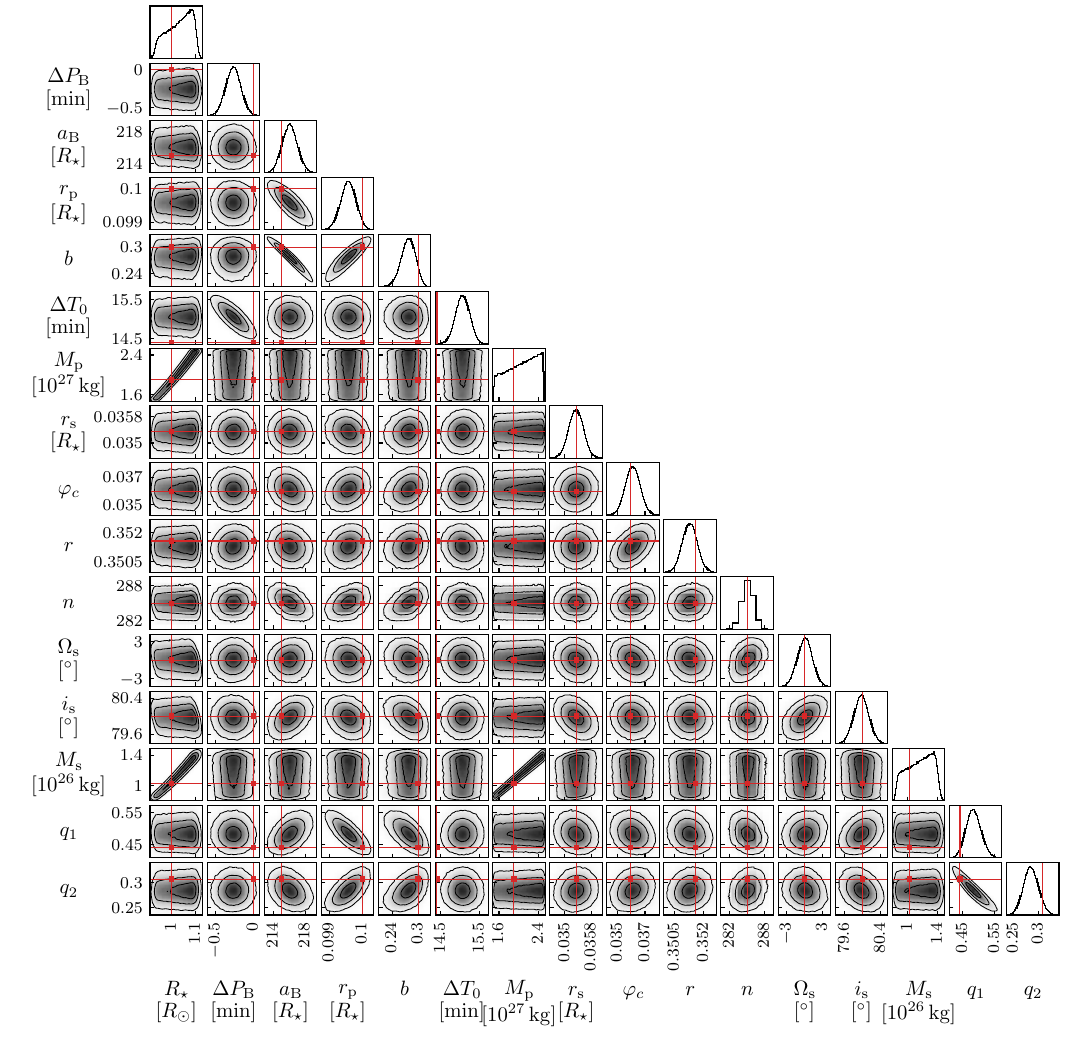}
\caption{Complete 16-coordinate posterior of the HH22 system in the sampled
vernier coordinates, where $(\Ps,\tau)$ is replaced by $(\varphi_c,r,n)$.
Plotting conventions follow Fig.~\ref{fig:corner_native_full}, with unsmoothed
histograms for the integer orbit count $n$. The combined posterior merges 48
independent \textsc{Epimetheus} runs ($2000$ live points, 64 slice steps),
yielding $\ln\Z=-626.70\pm0.07$.\label{fig:corner_vernier_full}}
\end{figure*}

Figures~\ref{fig:corner_native_full} and \ref{fig:corner_vernier_full} present
the complete 15- and 16-parameter corner plots of the HH22 benchmark system,
complementing the subset of projections shown in
Fig.~\ref{fig:corner_compare}. Both
figures display the exact same $200\,000$-sample posterior distribution.

\end{appendix}

\end{document}